\documentclass[10pt]{article}
\usepackage[letterpaper,margin=0.85in,top=0.8in,bottom=0.8in]{geometry}
\usepackage{amsmath,amssymb,amsthm,booktabs,tabularx,array,graphicx,xcolor}
\usepackage{microtype,enumitem,fancyhdr}
\usepackage[colorlinks=true,linkcolor=teal,citecolor=teal,urlcolor=teal]{hyperref}

\newtheorem{theorem}{Theorem}
\newtheorem{lemma}{Lemma}
\newtheorem{corollary}[theorem]{Corollary}
\theoremstyle{definition}
\newtheorem{definition}{Definition}
\newcommand{\E}{\mathbb E}

\newcommand{\COne}{C_1}

\newcommand{\Ka}{K_{\mathrm a}(N,\varepsilon,\delta)}
\newcommand{\Prb}{\Pr}
\newcommand{\tile}[2]{(#1,#2)}

\title{How Many Tiles Does It Take to Build a Line in Expectation and with Confidence?\thanks{This research was supported in part by National Science Foundation Grant CCF-2329918.}}
\author{robert.schweller }
\author{
  Divya Bajaj \qquad Bin Fu \qquad Robert Schweller\\[4pt]
  University of Texas Rio Grande Valley\\[2pt]
  {\small\texttt{divya.bajaj@utrgv.edu}\quad
  \texttt{bin.fu@utrgv.edu}\quad
  \texttt{robert.schweller@utrgv.edu}}
}
\date{}

\begin{document}

\maketitle

\begin{abstract}
We study the tile complexity of probabilistically assembling a line of expected length exactly $N$.  We establish the optimal one-pad bound
$3\log_3 N+O(1)$, characterize the minimum exactly, and give an
$O(\log N\log\log N)$-time algorithm for computing it. For two-pad
systems and flexible glues, we obtain the tight bound
$\Theta(\log N/\log\log N)$ for arbitrary integer targets.
We also derive bounds incorporating accuracy and confidence.
For fixed relative error $0<\varepsilon\le1/2$ and failure probability
at most $N^{-c}$, where $c>0$ is fixed, the optimal complexities are
$\Theta(\log^2 N)$ for one-pad systems and
$\Theta(\log^2 N/\log\log N)$ for two-pad systems and flexible glues.
For constant failure probability, the complexities match those for
expected length alone. All upper bounds preserve expected length
exactly $N$.
\end{abstract}
\section{Introduction}

A fundamental problem in self-assembly is to assemble a line of a target
length $N$ using as few tile entries as possible. We study this problem in
a probabilistic, one-dimensional variant of the abstract Tile Assembly
Model (aTAM)~\cite{Winfree1998,ChandranGopalkrishnanReif2012}. Tiles have west
and east binding interfaces, and growth proceeds eastward from a single
seed tile. A system consists of the seed and a multiset of nonseed tiles.
At each step, an entry is sampled uniformly with replacement and attaches
if its west interface is compatible with the exposed east interface of
the assembly; incompatible draws have no effect. Growth stops when no
tile can attach. The terminal length counts all tiles in the assembly,
including the seed.

Tile complexity measures the size of the local program specifying an
assembly~\cite{RothemundWinfree2000}. Here, the cost is the number of
entries in the tile multiset, counting multiplicities, plus the seed.
If the terminal length must equal $N$ with probability one, exactly $N$
distinct tile types, including the seed, are necessary and sufficient.
Indeed, repeating a nonseed tile type in a terminal assembly would allow
the intervening segment to be repeated before completing the same
terminal suffix, producing a different length with positive probability.
The problem changes substantially when only the \emph{expected} length
must equal $N$. Chandran, Gopalkrishnan, and Reif~\cite{ChandranGopalkrishnanReif2012}
established a tight $\Theta(\log N)$ bound for one-pad systems, in which
only matching nonnull glue labels bind. For two-pad systems, in which
each east and west interface carries two glues and one matching position
suffices for binding, they established an $O(\log N/\log\log N)$ upper
bound for infinitely many target lengths, together with a matching
asymptotic lower bound. They also obtained exponentially decaying tails
using $O(\log^3 N)$ entries for infinitely many target lengths.

\paragraph{Our contributions.}
We sharpen and extend these results. For one-pad systems, we give a
construction using at most $3\log_3 N+1$ entries and prove that at least
$3\log_3 N-1$ entries are necessary, determining the leading constant in
the optimal complexity. We then characterize the minimum exactly for
every positive integer target $N$ and give an algorithm that computes this minimum
in $O(\log N\log\log N)$ bit operations when $N$ is given in binary.

For two-pad systems and the more general flexible-glue model, we give
constructions for arbitrary positive integer target lengths, obtaining the tight
bound $\Theta(\log N/\log\log N)$ for every sufficiently large integer
$N$. This extends the earlier two-pad upper bound from infinitely many
targets to arbitrary targets.

Finally, we study \emph{concentration}: how many entries are needed for
the terminal length to be close to $N$ with high probability while
preserving expected length exactly $N$? Given an integer $N\ge2$ and
parameters $0<\varepsilon,\delta\le1/2$, we seek a system whose terminal
length $L$ satisfies
\[
  \E[L]=N,
  \qquad
  \Pr\bigl(|L-N|>\varepsilon N\bigr)\le\delta.
\]
We derive upper and lower bounds for the one-pad, two-pad, and
flexible-glue models. For fixed $\varepsilon$ and $\delta$, concentration
requires the same asymptotic tile complexity as prescribing the expected
length alone. For fixed $\varepsilon$ and failure probability
$\delta=N^{-c}$, where $c>0$ is fixed, the optimal complexities are
$\Theta(\log^2 N)$ for one-pad systems and
$\Theta(\log^2 N/\log\log N)$ for two-pad systems and flexible glues.
Every upper bound preserves the exact mean, and our lower bounds hold
even without a mean constraint. Table~\ref{tab:rev-comparison} compares
these results with prior work, and Table~\ref{tab:la-summary-main}
summarizes the bounds and their theorem references.

\paragraph{Verification and reproducibility.}
We support the results with complementary forms of validation.
The companion web application, \emph{Linear Assembly Lab}, implements
the one-pad and two-pad upper-bound constructions and supports tile-set
generation, stochastic simulation, and analysis of assembly-length
distributions~\cite{LinearAssemblyLab}. These simulations allow readers
to compare empirical behavior with the theoretical predictions.
We also provide a Lean formalization of the paper's
results~\cite{LinearAssembliesLean}. The formal proofs are conditional on
explicitly stated standard external theorems, and the algorithmic bounds
use a documented binary-arithmetic cost model. The repository contains
the formal proofs, a mapping from the paper's results to Lean
declarations, and instructions for reproducing the verification.
We have reviewed the formal definitions and theorem statements to
confirm that they faithfully represent the paper's models and claims.
We have also checked all proofs in the manuscript.

\paragraph{Related work.}
Algorithmic self-assembly studies how local interactions between simple
components generate global structure~\cite{Winfree1998}. DNA tile
experiments have demonstrated algorithmically generated
patterns~\cite{RothemundPapadakisWinfree2004} and reprogrammable molecular
computations~\cite{WoodsEtAl2019}, establishing a physical basis for this
computational viewpoint. For probabilistic growth, the role of randomness
depends on how a system is programmed and how the resources used to
specify its sampling probabilities are counted. Becker, Rapaport, and
R\'emila~\cite{BeckerRapaportRemila2006} studied fixed tile systems whose
concentrations program the expected dimensions of the resulting shapes.
Kao and Schweller~\cite{KaoSchweller2008} and
Doty~\cite{Doty2010} used relative tile concentrations to program
approximate and exact squares, respectively, with constant-size tile
sets. Kundeti and Rajasekaran~\cite{KundetiRajasekaran2012} further studied
probabilistic rectangle assembly using geometric and staircase sampling,
including high-probability guarantees on the resulting dimensions.
Chalk et al.~\cite{ChalkEtAl2017} studied randomness that remains reliable
under unknown but fixed tile concentrations, obtaining robust random
bits and constant-width assemblies with prescribed expected length.
Here, growth is confined to a single line, and attachment probabilities
are determined by integer tile multiplicities. Following
Chandran et al.~\cite{ChandranGopalkrishnanReif2012}, we charge for these
multiplicities, so specifying sampling probabilities is itself a charged
resource.
\begin{table}[t]
\centering
\small
\renewcommand{\arraystretch}{1.13}
\begin{tabularx}{\linewidth}{@{}>{\raggedright\arraybackslash}p{0.16\linewidth}
>{\raggedright\arraybackslash}X
>{\raggedright\arraybackslash}X
>{\raggedright\arraybackslash}X@{}}
\toprule
Objective & Earlier results \cite{ChandranGopalkrishnanReif2012}
          & Results in this paper & Main advance \\
\midrule
One-pad exact mean
&
$\Theta(\log N)$ for every integer target.
&
$3\log_3 N+O(1)$; exact characterization; minimum computable in
$O(\log N\log\log N)$ bit operations.
&
An exact optimization theorem and an efficient value algorithm.
\\
\addlinespace
Richer interfaces, exact mean
&
For two pads, an $O(\log N/\log\log N)$ upper bound for infinitely many
targets and a matching lower bound for every target.
&
$\Theta(\log N/\log\log N)$ for every sufficiently large integer target,
for both two-pad systems and flexible glues.
&
Optimal constructions for arbitrary targets.
\\
\addlinespace
Accuracy and confidence
&
Concatenated stages with exponential tails; an $O(\log^3 N)$
construction for infinitely many targets.
&
At fixed accuracy, tight mean-only orders for fixed failure probability;
tight $\Theta(\log^2 N)$ and
$\Theta(\log^2 N/\log\log N)$ orders for failure $N^{-c}$.
&
Matching upper and lower bounds on the cost of confidence, with exact
mean preserved by every upper bound.
\\
\bottomrule
\end{tabularx}
\caption{Comparison with the earlier linear-assembly results.
The cost includes the seed and all tile multiplicities. In the last row,
$0<\varepsilon\le 1/2$ is fixed, as are $\delta\in(0,1/2]$ in the
constant-failure regime and $c>0$ in the polynomial-failure regime.
The two polynomial-failure orders correspond to one-pad systems and
to two-pad/flexible-glue systems, respectively.}
\label{tab:rev-comparison}
\end{table}

\begin{table}[tbp]
\centering
\small
\renewcommand{\arraystretch}{1.5}
\setlength{\tabcolsep}{4pt}
\setlength{\belowcaptionskip}{4pt}
\caption{Main tile-complexity results for integer target length $N$.
All three objectives require $\mathbb{E}L=N$ exactly.}
\label{tab:la-summary-main}
\begin{tabularx}{\linewidth}{@{}>{\raggedright\arraybackslash}p{0.15\linewidth}
  *{3}{>{\centering\arraybackslash}X}@{}}
\toprule
Model
& Exact mean only
& Fixed failure probability
& Polynomially small failure \\
& $C_a(N)$
& $K_a(N,\varepsilon,\delta)$
& $K_a(N,\varepsilon,N^{-c})$ \\
\midrule
One-pad
& $3\log_3 N+O(1)$\par
  {\footnotesize Theorems~\ref{thm:one-upper} and~\ref{thm:one-lower}}
& $\Theta_{\varepsilon,\delta}(\log N)$\par
  {\footnotesize Corollary~\ref{cor:tight}}
& $\Theta_{\varepsilon,c}(\log^2 N)$\par
  {\footnotesize Corollary~\ref{cor:tight}} \\
\addlinespace[6pt]
Two-pad /\newline flexible glues
& $\Theta\!\left(\dfrac{\log N}{\log\log N}\right)$\par
  {\footnotesize Theorem~\ref{thm:rich-upper}}
& $\Theta_{\varepsilon,\delta}\!\left(\dfrac{\log N}{\log\log N}\right)$\par
  {\footnotesize Corollary~\ref{cor:tight}}
& $\Theta_{\varepsilon,c}\!\left(\dfrac{\log^2 N}{\log\log N}\right)$\par
  {\footnotesize Corollary~\ref{cor:tight}} \\
\bottomrule
\end{tabularx}
\par\smallskip
\begin{minipage}{\linewidth}
\footnotesize
The cost is $m=1+\sum_t\mu(t)$, including the seed and all tile
multiplicities. The concentration requirement is
$\Pr(|L-N|>\varepsilon N)\le\delta$.
In the last two columns, $0<\varepsilon\le1/2$ is fixed; the middle column
also fixes $0<\delta\le1/2$, and the last fixes $c>0$.
The expected-length bounds hold for every sufficiently large integer $N$.
\end{minipage}
\end{table}

\section{Definitions}
\subsection{Seeded probabilistic growth and cost}
A tile is an oriented unit square with west and east interfaces. North and
south sides are inert; rotations and reflections are not allowed. A single
distinguished seed $s$ starts the assembly. Its west interface is inert, so
growth occurs only at the east end. One tile attaches at a time, attachments
are irreversible, and assemblies do not attach to each other.

Let $\mathcal T$ be a finite multiset of nonseed tiles, with positive integer
multiplicity $\mu(t)$ for each distinct type $t$. At each draw, an entry is
sampled uniformly with replacement. An incompatible draw has no effect.
Given an exposed interface $x$ with at least one compatible tile, the next
successful attachment has distribution
\begin{equation}\label{eq:sampling}
  \Pr(t\mid x)=\frac{\mu(t)}{\sum_{u:\,u\text{ compatible with }x}\mu(u)}
  \qquad(t\text{ compatible with }x).
\end{equation}
Growth stops when no tile can attach. If $L$ is the terminal number of tiles,
then $L=1+$ the number of successful attachments. Failed draws and physical
waiting time do not contribute to $L$.

The \emph{tile} complexity is the charged multiset cardinality
\begin{equation}\label{eq:cost}
  m=1+\sum_{t\in\operatorname{supp}(\mathcal T)}\mu(t).
\end{equation}
The initial $1$ counts the seed.

We require \emph{haltability}: every reachable unfinished interface admits a
finite attachment path to a terminal interface. In a finite interface chain
this is equivalent to almost-sure termination with finite expected length.
The seed can never reattach because its west interface is inert.

\subsection{One-pad systems}
Let $\Sigma$ be a finite alphabet with an inert label $\bot$. A nonseed tile is
an ordered pair $t=(w_t,e_t)\in\Sigma^2$. It is compatible with exposed east
label $x$ precisely when
\[
  x=w_t\ne\bot.
\]
The seed is $(\bot,e_s)$. Labels are chosen as part of the system. Equality
of nonnull labels is the only permitted binding relation.

\subsection{Two-pad systems}
Each side carries an ordered pair of labels, one from each of two disjoint
position-specific alphabets. Write
$w_t=(w_{t,1},w_{t,2})$ and $e_t=(e_{t,1},e_{t,2})$.
The seed has west pair $(\bot,\bot)$. An exposed pair $x=(x_1,x_2)$ is
compatible with $t$ if and only if
\begin{equation}\label{eq:or}
  (x_1=w_{t,1}\ne\bot)\ \lor\ (x_2=w_{t,2}\ne\bot).
\end{equation}
This is an OR rule: one matching position suffices. Matching in both positions
does not double the probability of choosing that tile. Equation~\eqref{eq:sampling}
still counts each multiset entry once. The same definition extends to any
fixed number of pads by taking the OR over corresponding positions.

\subsection{Flexible glue systems}
Flexible glue functions were studied by Aggarwal et
al.~\cite{AggarwalEtAl2005} as a generalization permitting interactions
between unequal labels. Here, we use a symmetric binary compatibility
function. Each side has one label in a finite alphabet $\Sigma$, and the system specifies
a symmetric compatibility function
\[
 g:\Sigma\times\Sigma\longrightarrow\{0,1\},\qquad
 g(a,b)=g(b,a),\qquad g(\bot,a)=0.
\]
A tile $(w_t,e_t)$ attaches to exposed label $x$ exactly when $g(x,w_t)=1$.
Different labels may bind. The function $g$ is chosen as part of the system,
not fixed universally in advance. Compatibility permits attachment but does
not assign an additional sampling weight.

The tile objective~\eqref{eq:cost} does not charge separately for glue labels
or for the bits of $g$. Those bits \emph{are} included in the description used
by a computational verifier. Only labels that occur on tiles matter, so at
most $2m$ labels and $O(m^2)$ compatibility bits suffice.

Every one-pad system embeds in the two-pad model by leaving one position
inert. Every two-pad system embeds in the flexible model at the same cost:
encode each pair as a single label and let $g$ test~\eqref{eq:or}. Therefore, for any task in this paper, the required tile complexity for flexible glues is at most that for two-pad glues, which is at most that for one-pad glues.  Finally, unless a base is indicated, logarithms in this paper are natural.

\section{One-pad Systems: Tight Bounds for Expected Length}

In this section we show that the minimum tile complexity of expected length-$N$ linear assemblies for one-pad systems, denoted $C_1(N)$, satisfies $C_1(N) \leq 3\log_3 N + 1$, which is optimal up to additive constants.  We provide the upper-bound construction in Section~\ref{sec:1padUpper}, and derive the matching lower bound in Section~\ref{sec:1padLower}.

\subsection{Upper Bound}\label{sec:1padUpper}
\begin{theorem}[Upper bound for one-pad systems]\label{thm:one-upper}
For every integer $N\ge1$, there is a haltable one-pad system with exact
expected total length $N$ and
\[
  \COne(N)\le 3\log_3N+1.
\]
\end{theorem}

\subsubsection{Explicit ternary construction}
As one might guess based on all the ``3's", the construction is based on a base-$3$ representation of the target length $N$.
If $N=1$, use only the seed $\tile{\bot}{\bot}$. Henceforth let $N\ge2$.

\paragraph{Positive ternary digits.}
Write the required attachment count as
\begin{equation}\label{eq:one-positive-digits}
 M=N-1=\sum_{i=1}^{k} a_i3^{k-i},\qquad a_i\in\{1,2,3\}.
\end{equation}
We call this \emph{positive} base three because it uses no zero digits, and denote it by $(a_1 a_2 \ldots a_{k})_{3}^+$. The digits can be obtained by repeatedly
setting $a=1+((M-1)\bmod 3)$ and replacing $M$ by $(M-a)/3$ until $M=0$, and then
reversing the resulting digit list. The remainder rule makes this representation unique.

Choose distinct endpoint glues $g_1,\ldots,g_k$, one for each digit
\emph{position}. Repeated digit values still receive different endpoint
glues. The seed is $\tile{\bot}{A}$.

\paragraph{First digit.}
Create the following initial path based on the value of digit $a_1$, ending at $g_1$:
\begin{center}
\renewcommand{\arraystretch}{1.1}
\begin{tabular}{@{}c l l@{}}
\toprule
$a_1$ & Nonseed tile entries & Reset-glue convention\\
\midrule
1 & $\tile{A}{g_1}$ & Identify $B=g_1$.\\
2 & $\tile{A}{B},\ \tile{B}{g_1}$ & $A,B$ are fresh auxiliary glues.\\
3 & $\tile{A}{B},\ \tile{B}{C},\ \tile{C}{g_1}$ & $A,B,C$ are fresh auxiliary glues.\\
\bottomrule
\end{tabular}
\end{center}
Auxiliary glues are distinct from the $g_i$, except for the stated
identification when $a_1=1$. In every case, the unique tile with west glue
$A$ exposes $B$. This forced first attachment is preserved throughout.

\paragraph{Every later digit.}
For each $i=2,\ldots,k$, add the three entries in the row indexed by $a_i$:
\begin{center}
\renewcommand{\arraystretch}{1.1}
\begin{tabular}{@{}c l l l@{}}
\toprule
$a_i$ & Advance entry & First reset entry & Second reset entry\\
\midrule
1 & $\tile{g_{i-1}}{g_i}$ & $\tile{g_{i-1}}{B}$ & $\tile{g_{i-1}}{B}$\\
2 & $\tile{g_{i-1}}{g_i}$ & $\tile{g_{i-1}}{A}$ & $\tile{g_{i-1}}{B}$\\
3 & $\tile{g_{i-1}}{g_i}$ & $\tile{g_{i-1}}{A}$ & $\tile{g_{i-1}}{A}$\\
\bottomrule
\end{tabular}
\end{center}
At each $g_{i-1}$, the three entries are equiprobable. A reset exposes $A$
or $B$, so earlier tile types grow again at the right end. No tile has west
glue $g_k$, making it terminal.

\subsubsection{Example: \texorpdfstring{$N=100$}{N=100}}
The required attachment count is
\[
  99=3\cdot3^3+1\cdot3^2+2\cdot3+3=(3123)^+_3.
\]
Use the distinct digit glues $g_1,g_2,g_3,g_4$ and auxiliary glues $A,B,C$.
The complete system is given below; an entry with multiplicity two occupies
two slots in the multiset.

\begin{center}
\renewcommand{\arraystretch}{1.2}
\begin{tabular}{@{}l c c c@{}}
\toprule
Purpose & West glue & East glue & Multiplicity\\
\midrule
Seed & $\bot$ & $A$ & 1\\
\midrule
First digit $a_1=3$ & $A$ & $B$ & 1\\
 & $B$ & $C$ & 1\\
 & $C$ & $g_1$ & 1\\
\midrule
Second digit $a_2=1$ & $g_1$ & $g_2$ & 1\\
 & $g_1$ & $B$ & 2\\
\midrule
Third digit $a_3=2$ & $g_2$ & $g_3$ & 1\\
 & $g_2$ & $A$ & 1\\
 & $g_2$ & $B$ & 1\\
\midrule
Fourth digit $a_4=3$ & $g_3$ & $g_4$ & 1\\
 & $g_3$ & $A$ & 2\\
\bottomrule
\end{tabular}
\end{center}
There are $13$ charged entries including the seed, represented by $11$
distinct glue pairs. The terminal glue is $g_4$.

Let $h_i$ denote the expected attachment count of the \emph{prefix system}
containing the first $i$ digits and stopping at $g_i$. The analysis in Lemma~\ref{lem:one-ternary-step}
establishes $h_i=3h_{i-1}+a_i$, so
\[
 h_1=3,\qquad h_2=10,\qquad h_3=32,\qquad h_4=99.
\]
Consequently, the final system has $\E [L]=1+h_4=100$.

For a direct check of the \emph{final} system, let $E_x$ be the expected
number of future attachments from exposed glue $x$. Its equations are
\begin{align*}
 E_A&=1+E_B,& E_B&=1+E_C,& E_C&=1+E_{g_1},\\
 E_{g_1}&=1+\tfrac13 E_{g_2}+\tfrac23 E_B,\\
 E_{g_2}&=1+\tfrac13 E_{g_3}+\tfrac13 E_A+\tfrac13 E_B,\\
 E_{g_3}&=1+\tfrac13 E_{g_4}+\tfrac23 E_A,& E_{g_4}&=0.
\end{align*}
Their finite solution is
\[
 (E_A,E_B,E_C,E_{g_1},E_{g_2},E_{g_3},E_{g_4})
 =(99,98,97,96,89,67,0).
\]
This again gives $\E [L]=1+E_A=100$.

\subsubsection{Analysis}
\paragraph{Expected length analysis.}
For $i\ge1$, let $\mathcal T_i$ be the system containing the initial path and
the digit entries through position $i$. In this system $g_i$ is terminal.
Let $h_i$ be the expected number of attachments from $A$ to $g_i$.

\begin{lemma}\label{lem:one-ternary-step}
$h_1=a_1$ and $h_i=3h_{i-1}+a_i$ for $2\le i\le k$.
\end{lemma}
\begin{proof}
Reaching glue state $g_i$ first involves reaching $g_{i-1}$, which costs $h_{i-1}$.  Next, one of three equiprobable attachments occurs, which costs an additional 1.  If the attachment advances to $g_{i}$ (1/3 chance), then 0 additional cost is incurred.  If the attachment resets the state to $A$ (probability $\frac{a_i-1}{3}$), then this full reset incurs additional expected cost $h_i$.  If the attachment resets to state $B$ (probability $\frac{3-a_i}{3}$), then $h_i -1$ expected cost is incurred.  The expected cost is therefore:

\begin{equation}\label{eq:one-ternary-retry}
 h_i=h_{i-1}+1+\frac{a_i-1}{3}h_i+\frac{3-a_i}{3}(h_{i}-1).
\end{equation}

Rearranging gives $h_i = 3h_{i-1} + a_i$.
\end{proof}

\subsubsection{Proof of Theorem~\ref{thm:one-upper}}
\begin{proof}[Proof of Theorem~\ref{thm:one-upper}]
For $N=1$, the terminal seed has length and size one. For $N\ge2$,
unrolling Lemma~\ref{lem:one-ternary-step} gives
$h_k=\sum_{j=1}^{k}a_j3^{k-j}=N-1$. Including the seed yields
$\E [L]=1+h_k=N$.

There is one seed, $a_1$ entries in the initial path, and three entries for
each later digit. Thus the charged size is exactly
\begin{equation}\label{eq:one-ternary-size}
  m=1+a_1+3(k-1).
\end{equation}
This counts each repeated glue pair with its full multiplicity, as required
by~\eqref{eq:cost}.

For fixed $k$ and first digit $a_1$, the smallest target occurs when all later
digits equal $1$. Summing the resulting geometric series (empty if $k=1$),
\[
 N\ge\frac{(2a_1+1)3^{k-1}+1}{2}
   >\frac{2a_1+1}{2}\,3^{k-1}.
\]
For $a_1\in\{1,2,3\}$, the inequality $2a_1+1\ge3^{(a_1+2)/3}$ follows
by cubing: the three cases are $27\ge27$, $125\ge81$, and $343\ge243$.
Using~\eqref{eq:one-ternary-size}, we obtain
\[
 N>\frac12\,3^{k-1+(a_1+2)/3}
   =\frac12\,3^{(m+1)/3}.
\]
Taking logarithms gives the slightly sharper construction bound
\[
 m<3\log_3N+3\log_3 2-1
   =3\log_3N+0.892789\ldots
   <3\log_3N+1.
\]
The minimum $\COne(N)$ is at most the size of this construction, proving
the theorem.
\end{proof}


\subsection{Lower Bound}\label{sec:1padLower}
We now prove a matching lower bound for one-pad systems. We first bound the maximum expected length achievable with a given number of tiles, and then use this bound to obtain a lower bound on tile complexity.

\begin{definition}\label{def:F(r)}
Define $F(r)$ recursively by
\begin{equation}\label{eq:fr}
    F(0)=0,\qquad
 F(r)=\max_{1\le d\le r}d\bigl(F(r-d)+1\bigr)\quad(r\ge1).
\end{equation}
\end{definition}

Note that $F(r) \geq F(r-1)+1$, implying monotonicity.

\begin{lemma}\label{lem:recurrence}
Every haltable one-pad system with at most $r$ nonseed entries has expected total length at most $1+F(r)$.
\end{lemma}
\begin{proof}
    For each reachable glue $x$, let $h(x)$ be the expected remaining attachment count from $x$, and let $H=\max_x h(x)$. If $H=0$, the claim is immediate.

    Suppose $d$ tiles can attach at glue $x$, leading to glues $y_1, \ldots, y_d$. The first-step expectation equation gives $h(x) = 1 + \frac{1}{d} \sum_j h(y_j)$, where one is added for the tile that attaches. Thus, the average expected remaining attachment count of the successors is $h(x) - 1$. In particular, at least one successor has a strictly smaller expected remaining length than $h(x)$.

    Starting from a glue attaining $H$, follow a path of glues with strictly decreasing expected remaining lengths until reaching a terminal glue. Since the expected lengths decrease, no glue is visited twice, and the path eventually reaches a terminal glue. Write this path as $x_0,\ldots,x_\ell$, and let $d_i$ be the number of tiles that can attach at $x_i$. Define $\Delta_i = H - h(x_i)$. Using the first-step equation, $\sum_{j=1}^{d_i} (H-h(y_j)) = d_i(\Delta_i + 1)$. Since $H$ is the maximum expected remaining length, each term on the left is nonnegative. Since the next glue $x_{i+1}$ is one of the successors of $x_i$, we have $\Delta_{i+1} \leq d_i(\Delta_i + 1)$.

    Since each tile has only one west glue, and our path visits distinct glues, each tile can be counted in at most one $d_i$. Therefore, $\sum_i d_i \leq r$. Since $h(x_0) = H$ and $h(x_\ell) = 0$, we have $\Delta_0 = 0$ and $\Delta_\ell = H$. By the recurrence defining $F$, $\Delta_\ell \leq F(r)$. Since $\Delta_\ell = H$, it follows that $H \leq F(r)$. Finally, the expected attachment count from the seed is at most $H$. Therefore, including the seed itself, we have $\E [L] \leq 1 + H \leq 1 + F(r)$.
\end{proof}

\begin{lemma}\label{lem:inequality}
    For every integer $m\geq 1$,
    \[
    F(m-1) + \frac{3}{2} \leq \frac{23}{18}3^{m/3}.
    \]
\end{lemma}
\begin{proof}
    Let $r = m-1$ and $W_r = F(r) + \frac{3}{2}$. From the recurrence above defining $F$, we have
    \[
    W_0 = \frac{3}{2}, \qquad
    W_r = \max_{1\le d \le r} \left (d\cdot W_{r-d} + \frac{3-d}{2}\right).
    \]

    We now prove by strong induction that for every nonnegative $r$, 
    \[
    W_r \leq \frac{23}{18}3^{(r+1)/3}.
    \]

    For $r=0, \ldots, 5$, the recurrence gives $W_0, \ldots, W_5 = \frac{3}{2}, \frac{5}{2}, \frac{7}{2}, \frac{11}{2}, \frac{15}{2}, \frac{23}{2}$. The claimed inequality holds for these values, with equality at $r = 5$.

    Now, assume that for some $r \geq 6$, the inequality holds for all $0 \leq k < r$. That is, $W_k \leq \frac{23}{18}3^{(k+1)/3}$ for all $k < r$. We now prove the claim for $r$.
    
    Choose the $d$ that maximizes the recurrence for $W_r$. Then,
    \[
    \frac{W_r}{W_{r-d}} = d + \frac{3-d}{2W_{r-d}}.
    \]
    We now consider two cases. First, if $d\geq 3$, the second term is nonpositive, and $\frac{W_r}{W_{r-d}} \leq d \leq 3^{d/3}$. Second, if $d = 1$ or $2$, then $r - d \geq 4$. Since $W_r$ is nondecreasing, $W_{r-d} \geq W_4 = \frac{15}{2}$. Therefore, the ratio for $d = 1$ is at most $\frac{17}{15} < 3^{1/3}$, and for $d = 2$ is at most $\frac{31}{15} < 3^{2/3}$.

    Therefore, in every case we have $W_r \leq 3^{d/3}\cdot W_{r-d}$. Since $r-d < r$, we can apply the induction hypothesis.
    \[
    W_r \leq 3^{d/3}\cdot W_{r-d} \leq 3^{d/3}\cdot  \frac{23}{18}3^{(r-d+1)/3} = \frac{23}{18}3^{(r+1)/3}.
    \]
    Finally, substituting $r+1 = m$, and $W_r = F(r) + \frac{3}{2}$, we obtain $F(m-1) + \frac{3}{2} \leq \frac{23}{18}3^{m/3}$.
\end{proof}

\begin{theorem}[Lower bound for one-pad systems]\label{thm:one-lower}
Every one-pad system with expected length $N$
satisfies
\[
\COne(N)>3\log_3N-0.670.
\]
\end{theorem}
\begin{proof}
    Let $m$ be the total number of tile entries in the system, including the seed. Thus, there are $m-1$ nonseed entries.
    Using Lemmas~\ref{lem:recurrence} and \ref{lem:inequality} we have
    \[
    N + \frac{1}{2} \leq F(m-1) + \frac{3}{2} \leq \frac{23}{18}3^{m/3}.
    \]
    Taking logarithms gives
    \[
    \log_3\left(N + \frac{1}{2}\right) \leq \log_3\left( \frac{23}{18} \right) + \frac{m}{3}.
    \]
    Therefore,
    \[
    m \geq 3\log_3\left(N + \frac{1}{2}\right) - 3\log_3\left( \frac{23}{18} \right).
    \]
    Since
    \[
    N + \frac{1}{2} > N \qquad \text{and} \qquad
    3\log_3\left( \frac{23}{18} \right) = 0.6693602298\ldots < 0.670,
    \]
    we obtain
    \[
    m > 3\log_3 N - 0.670.
    \]
    Since this holds for every one-pad system with expected length $N$, it also holds for the minimum complexity $\COne (N)$, proving the theorem.
\end{proof}

\subsection{Exact one-pad characterization}

\begin{theorem}[Exact one-pad characterization]\label{thm:one-exact}
Among haltable one-pad systems with at most $r$ nonseed entries, every integer from $1$ through
$1+F(r)$ is attainable. Hence
\[
 \COne(N)=1+\min\{r\ge0:F(r)\ge N-1\}.
\]
\end{theorem}
\begin{proof}
Since the seed contributes one tile, we prove that every integer $0$ through $F(r)$ can be attained as the expected number of tile attachments.

We proceed by induction on $r$. For $r=0$, the seed-only construction has no additional attachments, so the claim holds.

For the inductive step, we maintain two properties: each construction has a unique nonnull terminal glue, and every construction with positive expected attachments begins with a deterministic tile $(A,B)$.

Choose a $d$ that maximizes the recurrence from Equation~\eqref{eq:fr}. If $d=r$, then $F(r) = r$, and deterministic paths suffice. 

Otherwise, $d<r$. By the inductive hypothesis, we can construct a system using at most $r-d$ nonseed entries with expected attachment count $h\in\{1,\ldots,F(r-d)\}$ and terminal glue $q$. Add $d$ entries with west glue $q$: one advances to a new terminal glue, $a-1$ entries reset to $A$, and
$d-a$ entries reset to $B$, where $1\leq a\leq d$.

Since all $d$ entries have the same west glue, each is selected with probability $1/d$. The original construction using at most $r-d$ entries contributes $h$ expected attachments before reaching $q$, followed by one attachment corresponding to one of the $d$ new entries. Let $h'$ be the expected attachment count of the new construction. A reset to $A$ requires an expected $h'$ additional attachments, while a reset to $B$ requires an expected $h'-1$ attachments. Thus,
\[
 h'=h+1+\frac{a-1}{d}h'+\frac{d-a}{d}(h'-1)
 \quad\Longrightarrow\quad h'=dh+a.
\]
For each fixed $h$, varying $a$ from $1$ to $d$ fills every integer from $dh+1$ through $d(h+1)$. Since $1\leq h \leq F(r-d)$, these constructions attain every integer from $d+1$ through $F(r)$. Deterministic
paths attain the remaining values $0,\ldots,d$. Each construction uses at most $r$ nonseed
entries and is haltable because each return to $q$ offers a positive probability of reaching a new terminal glue.

Thus, including the seed, every integer from $1$ through $F(r)+1$ is attainable as an expected length. Combining this with Lemma~\ref{lem:recurrence} gives $C_1(N) = 1 + \min\{r\geq 0:F(r)\geq N-1\}$.
\end{proof}

For example, to achieve an expected terminal length of $N=100$, we need $F(r)\geq99$. Since $F(10)=69$ and $F(11)=102$, the minimum is $r=11$. Including the seed, we obtain $C_1(100)=12$.

\begin{figure}[h]
\centering\includegraphics[width=0.88\textwidth]{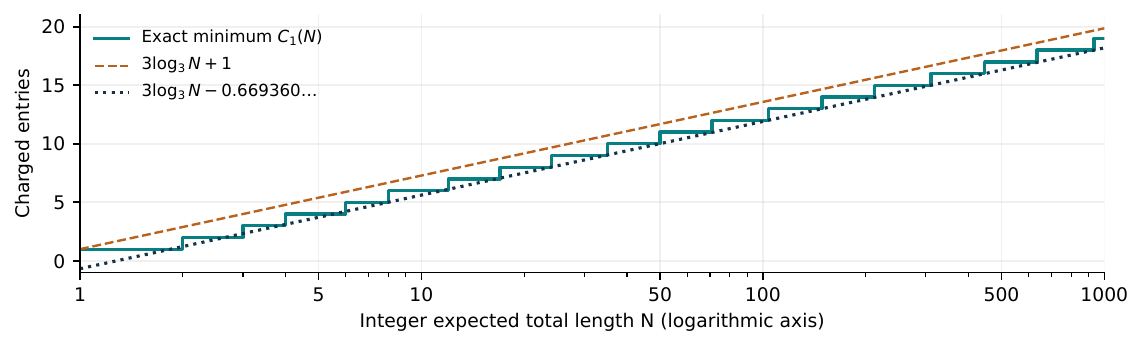}
\caption{The exact one-pad minimum and comparable logarithmic bounds.}
\label{fig:bounds}
\end{figure}


\section{Two-pad and flexible-glue size bounds}
\label{sec:rich-expected}

Chandran, Gopalkrishnan, and Reif~\cite[Sections~7.3--7.4]{ChandranGopalkrishnanReif2012}
proved an $\Omega(\log N/\log\log N)$ lower bound for two-pad systems and
gave a matching upper bound for infinitely many $N$. Their lower-bound
argument also applies to flexible glues, and we restate their lower-bound result in Theorem~\ref{thm:rich-lower}.  We give upper-bound constructions for flexible and two-pad systems that match this lower bound for every sufficiently large integer $N$, stated in Theorem~\ref{thm:rich-upper}.  The idea follows the one-pad construction in Section~\ref{sec:1padUpper}. We again read the positive-base representation of $N-1$, but in a higher base $b$, using the recurrence $h_i=bh_{i-1}+a_i$ to append a digit. With flexible glues, the reset tiles can be shared by all digit positions. Consequently, a base-$b$ construction with $k$ digits needs only $O(b+k)$ tiles. A small modification gives the
same bound with two pads.

\begin{theorem}[Lower bound for two-pad systems and flexible glues~\cite{ChandranGopalkrishnanReif2012}]
\label{thm:rich-lower}
For every sufficiently large integer $N$, any haltable two-pad or
flexible-glue system with expected total length $N$ requires
$\Omega(\log N/\log\log N)$ tile entries, counting multiplicities
and the seed. Equivalently,
\[
  C_a(N)=\Omega\!\left(\frac{\log N}{\log\log N}\right),
  \qquad a\in\{2,\mathrm f\}.
\]
\end{theorem}

\begin{theorem}[Tight bounds for two-pad systems and flexible glues]
\label{thm:rich-upper}
For every sufficiently large integer $N$,
\[
  C_a(N)=\Theta\!\left(\frac{\log N}{\log\log N}\right),
  \qquad a\in\{2,\mathrm f\}.
\]
\end{theorem}

The proof of Theorem~\ref{thm:rich-upper} is broken up into three subsections: Section~\ref{sec:flexConst}, where we present a construction and analysis for the flexible glue model based on a base-$b$ representation, Section~\ref{sec:twoPadConst}, where we extend this construction to work in the two-pad model, and Section~\ref{sec:optBase}, where we analyze the choice of base $b$ to achieve the $O(\log N /\log\log N)$ tile complexity result.

\subsection{Flexible glues: sharing the reset tiles}\label{sec:flexConst}

Fix $N\ge2$, put $M=N-1$, and choose an integer base $b\ge2$.
Write $M$ in positive base $b$:
\begin{equation}\label{eq:rich-positive-base}
  M=(a_1\cdots a_k)^+_b
   =\sum_{i=1}^{k}a_i b^{k-i},
  \qquad 1\le a_i\le b.
\end{equation}
These are the same positive digits used in the ternary construction, now
with an arbitrary base. To obtain them, repeatedly choose
$a=1+((M-1)\bmod b)$ and replace $M$ by $(M-a)/b$, then reverse the
resulting digit sequence. In particular, every positive integer has such
a representation, and $k\le1+\log_b M$.

\paragraph{Initial path and advance tiles.}
Choose distinct digit glues $g_1,\ldots,g_k$. Start the seed at a fresh
glue $A$, and make a deterministic path of $a_1$ attachments from $A$ to
$g_1$. Denote its first exposed glue by $B$, so the first tile is always
$(A,B)$. More explicitly, choose
\[
  z_0=A,\quad z_1=B,\quad z_{a_1}=g_1
\]
and add $(z_{j-1},z_j)$ for $1\le j\le a_1$, using fresh interior glues.
If $a_1=1$, this is the single tile $(A,g_1)$ and $B=g_1$.
For each later digit $a_i$, add one advance tile
\[
  T_i=(g_{i-1},g_i),\qquad 2\le i\le k.
\]

\paragraph{Two shared reset pools.}
Add the following $2(b-1)$ tile types, each with multiplicity one:
\begin{equation}\label{eq:rich-reset-pools}
  R_j=(\rho_j,A),\qquad S_j=(\sigma_j,B),
  \qquad 1\le j\le b-1.
\end{equation}
The labels $\rho_j$ and $\sigma_j$ are all fresh and occur only on west
sides. The $R_j$ tiles restart the entire construction at $A$; the $S_j$
tiles restart at $B$, skipping its forced first attachment.

Give every nonnull glue its usual self-match, $g(x,x)=1$. For each
$2\le i\le k$, also allow exactly the following unequal pairs to bind,
together with their symmetric counterparts:
\begin{equation}\label{eq:rich-flex-compatibility}
\begin{aligned}
  g(g_{i-1},\rho_j)&=1 &&(1\le j\le a_i-1),\\
  g(g_{i-1},\sigma_j)&=1 &&(1\le j\le b-a_i).
\end{aligned}
\end{equation}
All other unequal pairs have compatibility zero, and the null label
remains inert. Thus, at $g_{i-1}$ the compatible tiles are precisely
\begin{equation}\label{eq:rich-flex-choices}
  \underbrace{T_i}_{1\text{ advance}},\qquad
  \underbrace{R_1,\ldots,R_{a_i-1}}_{a_i-1\text{ resets to }A},\qquad
  \underbrace{S_1,\ldots,S_{b-a_i}}_{b-a_i\text{ resets to }B}.
\end{equation}
Empty ranges contribute no tiles. There are exactly $b$ compatible types,
so each is chosen with probability $1/b$ at the next successful attachment.
The same reset tiles serve all digit positions; only their compatibility
with the exposed digit glue changes.

\begin{figure}[htbp]
\centering
\setlength{\unitlength}{1pt}
\begin{picture}(490,138)(0,-10)
  \put(18,45){\framebox(34,20){$A$}}
  \put(98,45){\framebox(34,20){$B$}}
  \put(303,45){\framebox(54,20){$g_{i-1}$}}
  \put(428,45){\framebox(54,20){$g_i$}}
  \put(52,55){\vector(1,0){46}}
  \put(75,72){\makebox(0,0){\small forced tile}}
  \put(132,55){\vector(1,0){171}}
  \put(217,72){\makebox(0,0){\small earlier stages}}
  \put(357,55){\vector(1,0){71}}
  \put(392,72){\makebox(0,0){\small one choice}}
  \put(330,65){\line(0,1){45}}
  \put(35,110){\line(1,0){295}}
  \put(35,110){\vector(0,-1){45}}
  \put(182,122){\makebox(0,0){\small $a_i-1$ choices: reset to $A$}}
  \put(330,45){\line(0,-1){40}}
  \put(115,5){\line(1,0){215}}
  \put(115,5){\vector(0,1){40}}
  \put(222,-5){\makebox(0,0){\small $b-a_i$ choices: reset to $B$}}
\end{picture}
\caption{The choices for digit $a_i$. Each outgoing choice at $g_{i-1}$
places one tile. A reset to $B$ saves exactly the forced attachment from
$A$ to $B$. The middle segment represents all earlier stages, including
their resets; it has length zero when $B=g_{i-1}$.}
\label{fig:rich-shared-resets}
\end{figure}
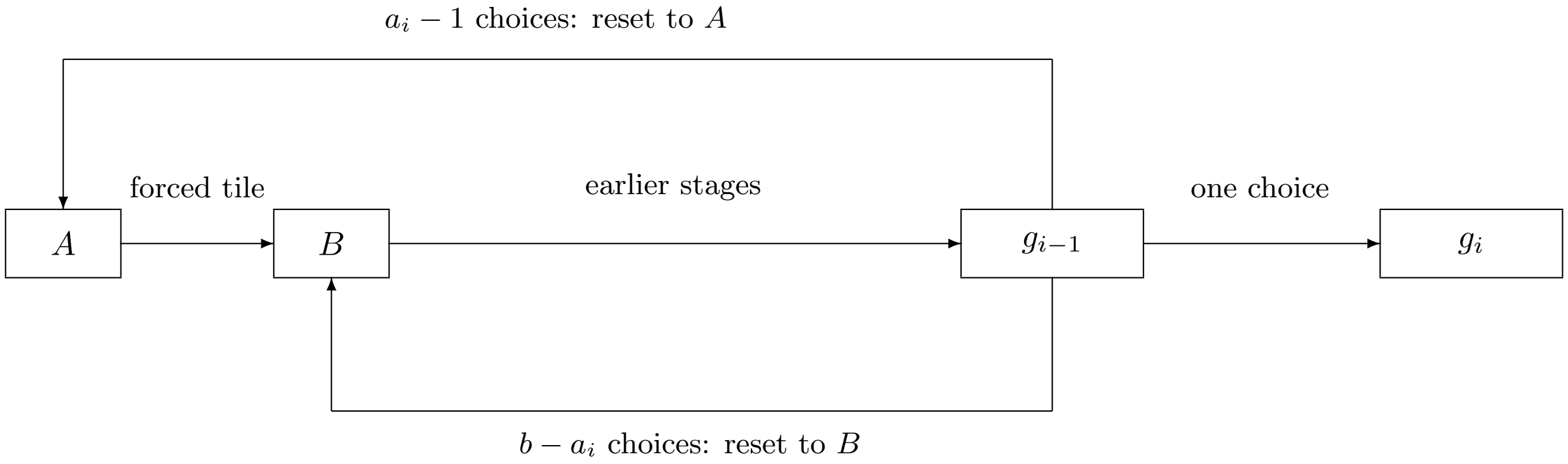


\paragraph{Expected length.}
Let $h_i$ be the expected number of attachments from $A$ until the
\emph{first visit} to $g_i$ in this system. This definition lets us analyze
each prefix even though intermediate digit glues also accept reset tiles.
We have $h_1=a_1$. Since the first attachment from $A$ is forced and ends
at $B$, the expected number of attachments from $B$ to $g_i$ is $h_i-1$.
To reach $g_i$, the process first reaches $g_{i-1}$, places one more tile,
and either advances or resets as in~\eqref{eq:rich-flex-choices}. Hence
\begin{equation}\label{eq:rich-flex-renewal}
  h_i=h_{i-1}+1+\frac{a_i-1}{b}h_i
                   +\frac{b-a_i}{b}(h_i-1).
\end{equation}
Rearranging gives exactly the digit recurrence
\begin{equation}\label{eq:rich-digit-recurrence}
  h_1=a_1,\qquad h_i=bh_{i-1}+a_i\quad(2\le i\le k).
\end{equation}
Thus $h_k=M$, and the terminal length, including the seed, has
$\E[L]=1+h_k=N$.

The number of tile types, including the seed, is
\begin{equation}\label{eq:rich-flex-cost}
  m_{\mathrm f}
  =1+a_1+(k-1)+2(b-1)
  =a_1+k+2b-2
  \le k+3b-2.
\end{equation}
Unused reset types can be omitted. In particular, when $k=1$, the initial
deterministic path alone suffices.

\paragraph{Example: $N=100$.}
Taking $b=3$ gives $M=99=(3123)^+_3$, as in the one-pad example.
Use the initial path $A\to B\to C\to g_1$, the three advance tiles
$T_2,T_3,T_4$, and the four shared reset tiles $R_1,R_2,S_1,S_2$.
The choices are
\begin{center}
\begin{tabular}{cccl}
\toprule
Exposed glue & Next digit & Compatible types & Prefix expectation\\
\midrule
$g_1$ & $a_2=1$ & $T_2,S_1,S_2$ & $h_2=3\cdot3+1=10$\\
$g_2$ & $a_3=2$ & $T_3,R_1,S_1$ & $h_3=3\cdot10+2=32$\\
$g_3$ & $a_4=3$ & $T_4,R_1,R_2$ & $h_4=3\cdot32+3=99$\\
\bottomrule
\end{tabular}
\end{center}
This uses $1+3+3+4=11$ tile types, including the seed, all with
multiplicity one.

\subsection{A two-pad implementation}\label{sec:twoPadConst}

For two pads, we retain the same digits and recurrence. At each digit
interface, one pad enables a common pool of $b-2$ reset tiles, all leading
to $B$. The other pad enables two tiles specific to that digit: an advance
tile and a reset tile whose destination encodes $a_i$. A shared
deterministic delay path supplies all necessary reset destinations.

Here is an explicit specification. Bold symbols denote two-pad interfaces.
Choose fresh first-pad labels $A,c,d_1,\ldots,d_{b-2}$ and fresh
second-pad labels $u_1,\ldots,u_k,\xi_1,\ldots,\xi_{b-2}$, and set
\[
  \mathbf A=(A,\bot),\qquad
  \mathbf g_i=(c,u_i)\ (i<k),\qquad
  \mathbf g_k=(\bot,u_k).
\]
The seed exposes $\mathbf A$. Make the initial deterministic path of
$a_1$ tiles from $\mathbf A$ to
$\mathbf g_1$, using fresh first-pad labels and null second pads at its
interior interfaces. Write $\mathbf B$ for the interface after its first
tile; as before, $\mathbf B=\mathbf g_1$ if $a_1=1$.

Write $\mathbf d_j=(d_j,\bot)$ and $\mathbf d_0=\mathbf A$. Add a common
delay path with one tile $(\mathbf d_j,\mathbf d_{j-1})$ for each
$1\le j\le b-2$. From $\mathbf d_j$, exactly $j$ attachments are needed
to expose $\mathbf A$. For each digit, define its reset destination by
\begin{equation}\label{eq:rich-two-reset-destination}
  \mathbf v_i=
  \begin{cases}
    \mathbf B, & a_i=1,\\
    \mathbf A, & a_i=2,\\
    \mathbf d_{a_i-2}, & 3\le a_i\le b.
  \end{cases}
\end{equation}
Apart from the seed and the initial path, the entire tile set is as follows:
\begin{center}
\begin{tabular}{llll}
\toprule
Tile & West interface & East interface & Range\\
\midrule
Advance $T_i$ & $(\bot,u_{i-1})$ & $\mathbf g_i$ & $2\le i\le k$\\
Digit reset $Q_i$ & $(\bot,u_{i-1})$ & $\mathbf v_i$ & $2\le i\le k$\\
Common reset $C_j$ & $(c,\xi_j)$ & $\mathbf B$ & $1\le j\le b-2$\\
Delay $D_j$ & $\mathbf d_j$ & $\mathbf d_{j-1}$ & $1\le j\le b-2$\\
\bottomrule
\end{tabular}
\end{center}
All types have multiplicity one. The labels $\xi_j$ never occur on east
sides; they distinguish the common reset tiles without adding matches.
At $\mathbf g_{i-1}$, exactly $b$ tiles can attach: $T_i$, $Q_i$, and
$C_1,\ldots,C_{b-2}$. The initial and delay paths are deterministic, and
$\mathbf g_k$ is terminal because it has no $c$ pad and no west pad is
labeled $u_k$. These observations also establish haltability.

Define $h_i$ as the expected attachment count from $\mathbf A$ to the
first visit to $\mathbf g_i$. Again $h_1=a_1$, and the remaining
expectation from $\mathbf B$ is $h_i-1$. From the digit reset destination
$\mathbf v_i$, the remaining expectation is $h_i+a_i-2$: this is
$h_i-1$ when $a_i=1$, $h_i$ when $a_i=2$, and otherwise $a_i-2$ delay
attachments followed by a restart at $\mathbf A$. Consequently,
\begin{equation}\label{eq:rich-two-renewal}
  h_i=h_{i-1}+1+\frac{b-2}{b}(h_i-1)
                    +\frac{1}{b}(h_i+a_i-2)
  \quad\Longrightarrow\quad h_i=bh_{i-1}+a_i.
\end{equation}
Thus this implementation also has $\E[L]=N$. Its tile count is
\begin{equation}\label{eq:rich-two-cost}
  m_2=1+a_1+2(k-1)+2(b-2)
     =a_1+2k+2b-5
     \le2k+3b-5.
\end{equation}
When $b=2$, the common reset pool and delay path are empty; the same
formulas apply. When $k=1$, we may again use just the initial path.

\subsection{Choosing the base}\label{sec:optBase}

\begin{proof}[Proof of Theorem~\ref{thm:rich-upper}]
Equations~\eqref{eq:rich-flex-cost} and~\eqref{eq:rich-two-cost}, together
with $k\le1+\log_b(N-1)$, give in either model
\[
  C_a(N)=O\!\left(b+\frac{\log N}{\log b}\right).
\]
For example, choose
\[
  b=\max\{2,\lceil\sqrt{\log N}\rceil\}.
\]
Here $\log b=\Theta(\log\log N)$ and $b=O(\log N/\log\log N)$ as
$N\to\infty$. Substitution gives the claimed upper bounds, with expected
total length \emph{exactly} $N$. Theorem~\ref{thm:rich-lower} supplies the
matching lower bounds. A terminal seed handles $N=1$.
\end{proof}

\section{Minimum Tile Set Problem}
Minimum tile-set optimization is a classical problem in algorithmic
self-assembly~\cite{AdlemanEtAl2002}. Here, the target is a prescribed
expected length and the objective charges tile multiplicities.  For $a\in\{1,2,\mathrm f\}$, let $C_a(N)$ be the minimum charged size among
haltable systems in model $a$ (1 for the one-pad model, 2 for two-pad, and f for flexible) satisfying $\E [L]=N$. Define the value problem
$\operatorname{MIN}_a$: given binary $N\ge1$, output $C_a(N)$.  We measure running time in bit operations.

Based on Definition~\ref{def:F(r)} and Theorem~\ref{thm:one-exact}, our solution to $\operatorname{MIN}_1$ is to find the minimum value $r$ such that $F(r) \geq N-1$.  We first show in Lemma~\ref{lem:one-min-reduced} that $F(r)$ only needs to consider $d\leq 3$.  We then apply this lemma in a simple dynamic programming algorithm to achieve $O(\log^2 N)$ runtime in Theorem~\ref{thm:one-minimum}, and then again in a more sophisticated algorithm based on a closed-form solution of $F(r)$ to achieve runtime $O(\log N \log\log N)$ in Theorem~\ref{thm:one-minimum-fast}.  We leave open the problem of designing polynomial-time algorithms for $\operatorname{MIN}_2$ and $\operatorname{MIN}_f$.

\begin{lemma}[Reduced recurrence for $F$]\label{lem:one-min-reduced}
For every integer $r\ge1$, any value of $d$ attaining the maximum in
Definition~\ref{def:F(r)} satisfies $d\le3$. Consequently,
\begin{equation}\label{eq:one-min-reduced}
 F(r)=\max_{1\le d\le\min\{3,r\}}
             d\bigl(F(r-d)+1\bigr).
\end{equation}
\end{lemma}
\begin{proof}
The claim is immediate for $r\le3$. Otherwise, consider any
$4\le d\le r$ and put $x=F(r-d)\ge0$. By the recurrence defining $F$,
\[
 F(r-2)\ge(d-2)(x+1).
\]
Therefore, the candidate with $d=2$ satisfies
\begin{align*}
 2\bigl(F(r-2)+1\bigr)
 &\ge 2(d-2)(x+1)+2\\
 &=d(x+1)+(d-4)(x+1)+2\\
 &>d(x+1).
\end{align*}
Thus every candidate with $d\ge4$ is strictly smaller than the candidate
with $d=2$, and cannot attain the maximum.
\end{proof}

\begin{theorem}\label{thm:one-minimum}
The one-pad minimum tile set problem, with $N$ given in binary, is
solvable in $O(\log^2 N)$ bit operations.
\end{theorem}
\begin{proof}
Consider $F(r)$ from Definition~\ref{def:F(r)}. By
Theorem~\ref{thm:one-exact}, it suffices to find the smallest $r$ for
which $F(r)\ge N-1$, and then return $r+1$ to include the seed.
The case $N=1$ is immediate, so assume $N\ge2$.

Starting with $F(0)=0$, successively compute $F(1),F(2),\ldots$ using
Lemma~\ref{lem:one-min-reduced}, stopping at the first index $r$ with
$F(r)\ge N-1$. Equation~\eqref{eq:one-min-reduced} uses at most three
previous values, so each iteration requires only a constant number of
additions, comparisons, and multiplications by $2$ or $3$.

Theorem~\ref{thm:one-upper} implies that the stopping index is
$r=C_1(N)-1=O(\log N)$. Before the stopping iteration, every computed
value is less than $N-1$, so every candidate evaluated by the algorithm
is at most $3(N-1)$. Hence all integers involved have $O(\log N)$ bits.
Each iteration therefore takes $O(\log N)$ bit operations, and the
$O(\log N)$ iterations take $O(\log^2 N)$ bit operations in total.
\end{proof}

The running time can be improved by deriving a closed form for $F(r)$.
This reduces the search to a constant number of exact comparisons with
powers of three. These powers can be evaluated efficiently using the
fast integer-multiplication algorithm of Harvey and
van der Hoeven~\cite{HarveyVanDerHoeven2021}.

\begin{theorem}\label{thm:one-minimum-fast}
The one-pad minimum tile set problem, with $N$ given in binary, is
solvable in $O(\log N\log\log N)$ bit operations.
\end{theorem}
\begin{proof}
By Theorem~\ref{thm:one-exact}, it suffices to find the smallest $r$ for
which $F(r)\ge N-1$. We use the reduced recurrence from
Lemma~\ref{lem:one-min-reduced} to obtain a closed form for $F$.

The initial values are
\[
 F(0),\ldots,F(7)=0,1,2,4,6,10,15,22.
\]
Substitution into~\eqref{eq:one-min-reduced} gives, by induction,
\begin{equation}\label{eq:one-min-closed}
 F(3q+5+j)=\frac{c_j3^q-3}{2},
 \qquad q\ge0,\quad j\in\{0,1,2\},
 \qquad (c_0,c_1,c_2)=(23,33,47).
\end{equation}
For completeness, the three cases with $q=0$ are the initial values
$F(5),F(6),F(7)$. For $q\ge1$, put $p=3^{q-1}$. Twice the three
candidates in~\eqref{eq:one-min-reduced}, in the order $d=1,2,3$, are
\[
\begin{array}{c|ccc}
 r & d=1 & d=2 & d=3\\ \hline
 3q+5 & 47p-1 & 66p-2 & 69p-3\\
 3q+6 & 69p-1 & 94p-2 & 99p-3\\
 3q+7 & 99p-1 & 138p-2 & 141p-3
\end{array}
\]
In every row, the last entry is largest, proving the induction.

The cases $N\le7$ are handled by the initial values. For $N\ge8$, set
$Y=2N+1$ and define
\[
 q_j=\min\{q\in\mathbb{Z}_{\ge0}:c_j3^q\ge Y\},
 \qquad j=0,1,2.
\]
Equation~\eqref{eq:one-min-closed} then gives the exact answer
\begin{equation}\label{eq:one-min-algorithm}
 C_1(N)=1+\min_{j\in\{0,1,2\}}(5+j+3q_j).
\end{equation}

We now show how to find the three exponents within the claimed time bound.
Let $b$ be the binary length of $N$, and let $B=b+1$ be that of $Y$.
Compute a rational approximation $\widetilde\beta$ to
$\beta=\log_3 2$ satisfying
\[
 |\widetilde\beta-\beta|\le\frac{1}{4B},
 \qquad u=(B-1)\widetilde\beta,
 \qquad a=\lfloor u\rfloor.
\]
This approximation takes $(\log B)^{O(1)}$ bit operations. For example,
truncate the geometrically convergent series
\[
 \log x=2\sum_{\ell\ge0}\frac{1}{2\ell+1}
           \left(\frac{x-1}{x+1}\right)^{2\ell+1},
 \qquad x\in\{2,3\},
\]
after $O(\log B)$ terms and take the quotient of the two approximations.

Since $2^{B-1}\le Y<2^B$, we have
\[
 |\log_3Y-u|<\beta+\frac14<1.
\]
Also $2<\log_3c_j<4$. Consequently,
\[
 q_j=\max\{0,\lceil\log_3Y-\log_3c_j\rceil\}
 \in\{\max\{0,a+s\}:s\in\{-5,-4,\ldots,1\}\}.
\]
There are at most seven candidate exponents. We determine each $q_j$
by exact comparisons of $c_j3^q$ with $Y$ over this candidate set;
the approximations only locate the candidates and do not decide any
threshold comparison.

All candidate exponents are $O(b)$, and the integers being compared have
$O(b)$ bits. Using repeated squaring and the
$O(t\log(t+1))$-time multiplication algorithm of Harvey and
van der Hoeven~\cite{HarveyVanDerHoeven2021}, each required power of three
can be computed in
\[
 O\!\left(
 \sum_{i=0}^{O(\log b)}
 \left(\frac{b}{2^i}+1\right)
 \log\left(\frac{b}{2^i}+2\right)
 \right)
 =O\bigl(b\log(b+1)\bigr)
\]
bit operations. The constant number of comparisons and multiplications
by $c_j$ take $O(b)$ additional time. The rational approximation above
has smaller asymptotic cost. Thus~\eqref{eq:one-min-algorithm} is evaluated
in $O(b\log(b+1))=O(\log N\log\log N)$ bit operations, as claimed.
\end{proof}

\section{Concentrated Bounds and Tight Fixed-Accuracy Regimes}
So far, we have studied the tile complexity required to achieve a prescribed expected length. However, an exact expectation does not guarantee that the assembled line will be close to the target length. We now consider systems that must also satisfy a concentration requirement and establish upper and lower bounds on their tile complexity.

Let $L$ be the final number of tiles, including the seed. For integer $N\ge2$ and $0<\varepsilon,\delta\le1/2$, define $\Ka$, $a\in \{1,2,f\}$, as the minimum complexity for the respective model (one-pad, two-pad, flexible) subject to
\begin{equation}\label{eq:task}
\E [L]=N,\qquad \Prb(|L-N|>\varepsilon N)\le\delta.
\end{equation}

Let
\begin{equation}\label{eq:parameters}
R=\min\{N,\lceil\varepsilon^{-2}\log(2/\delta)\rceil\},\quad
S=\min\{N,\log(1/\delta)\},\quad G=S\log(1+N/S).
\end{equation}

\begin{definition}
    For $x > 0$, define
    \begin{equation}\label{eq:phix}
        \Phi(x)=\frac{\log (1+x)}{\log (2+\log (1+x))}.
    \end{equation}
    The function $\Phi(x)$ is a regularized form of $\log x/ \log \log x$. The added constants ensure that it remains positive and well-defined for all $x > 0$. For sufficiently large $x$,
    \[
        \Phi(x)=\Theta\left(\frac{\log x}{\log \log x}\right).
    \]
\end{definition}

\begin{theorem}[Accuracy and confidence bounds]\label{thm:concentration}
For the parameters defined in~\eqref{eq:parameters}, the following bounds hold:
\begin{align}
K_1(N,\varepsilon,\delta)
&=O\!\left(R\log(1+N/R)\right),\label{eq:upperone}\\
K_1(N,\varepsilon,\delta)
&=\Omega\!\left(\max\{G,\min(N,\varepsilon^{-1})\}\right),\label{eq:lowerone}\\
K_{\mathrm f}(N,\varepsilon,\delta)\le K_2(N,\varepsilon,\delta)
&=O\!\left(R\Phi(N/R)\right),\label{eq:uppertwo}\\
K_a(N,\varepsilon,\delta)
&=\Omega\!\left(\max\left\{S,\frac{G}{\log(2+G)},\min(N,\varepsilon^{-1})\right\}\right)
\quad(a=2,\mathrm f).\label{eq:lowertwo}
\end{align}
All upper bounds attain $\E [L]=N$ exactly. All lower bounds hold with no mean constraint. The two-pad upper bound and the general lower bound also apply to every fixed $\kappa\ge2$.
\end{theorem}

\subsection{Upper Bounds}

To establish the upper bounds, we construct smaller blocks with prescribed expected numbers of tile attachments and concatenate them to form a complete assembly. We first adapt the earlier constructions for one-pad and two-pad systems and then show how concatenating these blocks allows us to control the probability of deviating from the target length.

An \emph{appendable block} is a tile construction that begins at a designated input interface and ends at a designated output interface. Let $X_M$ denote the random number of tiles placed during the growth of the block, where $\E[X_M] = M$ for $M \geq 1$. To obtain such a block from either of the earlier constructions, we take the system with target length $N = M+1$, omit its seed, and begin from the interface previously exposed by that seed.

\subsubsection{One-pad Block Construction}

\begin{lemma}[One-pad blocks]\label{lem:oneblock}
For every integer $M\ge1$, there is an appendable one-pad block with $\E[X_M] = M$ and at most $3\log_3(M+1)$ nonseed tile entries, counting multiplicity. At every reachable unfinished interface, the expected number of remaining tile attachments is at most $M$.
\end{lemma}
\begin{proof}
    We use the positive base-$3$ construction from Section~\ref{sec:1padUpper} with the target length $N = M+1$. By Theorem~\ref{thm:one-upper}, this construction has expected total length $M+1$ and uses at most $1 + 3\log_3(M+1)$ tile entries, counting multiplicities and the seed. Removing the seed gives an appendable block with expected number of attachments $M$ and at most $3\log_3(M+1)$ entries.
    
      It remains to bound the expected number of remaining tile attachments from any unfinished interface. Let $x$ be any reachable unfinished interface. Every assembly starting at the input interface $A$ must visit $x$ before reaching the output interface $g_k$, because the construction progresses through the initial deterministic path to $g_1$ and the digit interfaces are in order.

    Let $\tau_x$ denote the number of attachments until the first visit to $x$, and let $r(x)$ be the expected number of remaining attachments from $x$ to $g_k$. Since future growth depends only on the exposed glue, we have
    \[
    M = \E [\tau_x] + r(x).
    \]

    As $\E [\tau_x] \geq 0$, it follows that $r(x) \leq M$. Thus, the expected number of remaining attachments from any unfinished interface is at most $M$.    
\end{proof}

\subsubsection{Two-pad Block Construction}

\begin{lemma}[Two-pad blocks]\label{lem:twoblock}
    For every integer $M\ge1$, there exists an equimolar appendable two-pad block with $\E[X_M] = M$ and $O(\Phi(M))$ tile types. At every reachable unfinished interface, the expected number of remaining tile attachments is at most $2M$.
\end{lemma}
\begin{proof}
    We use the positive base-$b$ construction from Section~\ref{sec:rich-expected} with digits $a_1, a_2, \ldots, a_k$ representing $M$. As established in Theorem~\ref{thm:rich-upper}, the construction achieves an expected terminal length of $N=M+1$. Removing the seed gives an appendable block with $\E[X_M] = M$. The construction uses $O(b + k)$ tile types, where $k\leq 1 + \log_b M$. As in Section~\ref{sec:optBase}, choose
    \[
        b = \max\{2,\lceil\sqrt{\log(M+1)}\rceil\}.
    \]
    Then $\log b = \Theta(\log \log M)$, and $b=O(\log M/\log\log M)$ as $M\to \infty$. Therefore, the number of tile types is
    \[
    O\left(b + \frac{\log M}{\log b}\right) =  O\left(\frac{\log M}{\log \log M}\right) = O(\Phi(M)).
    \]

    It remains to bound the expected number of remaining attachments from any unfinished interface. As in the one-pad construction, every assembly starting at the interface $\mathbf{A}$ must visit each interface along the initial path and each digit interface before reaching the output. By the same first-visit argument used in Lemma~\ref{lem:oneblock}, the expected number of remaining attachments from any of these interfaces is at most $M$.

    The only other reachable interfaces lie on the shared delay path. From a delay interface $\mathbf{d_j}$, exactly $j$ deterministic attachments return the assembly to $\mathbf{A}$, where the expected number of remaining attachments is $M$. Thus, the expected total number of remaining attachments is $j+M$.

    A delay interface $\mathbf{d_j}$ can only be reached when some digit $a_i$ satisfies $j \leq a_i - 2$. Since $a_i \leq M$, we have
    \[
    j \leq M - 2 \qquad \Rightarrow j+M \leq 2M - 2 < 2M.
    \]
\end{proof}

\subsubsection{Concentration by Concatenation}

\begin{lemma}[Uniform block tail]\label{lem:uniformtail}
    For either block construction and every integer $j\geq 0$, $\Pr(X_M > 4Mj) \leq 2^{-j}$.
\end{lemma}
\begin{proof}
    For either block construction, the expected number of remaining attachments from any unfinished interface is at most $2M$. By Markov's inequality, the probability of requiring more than $4M$ additional attachments is
    \[
    \Pr(X_M > 4M) \leq \frac{2M}{4M} = \frac{1}{2}.
    \]

    If the block remains unfinished after $4M$ attachments, the same bound applies from its current interface. Therefore, the conditional probability of requiring another $4M$ attachments is also at most $\frac{1}{2}$. Repeating this argument over successive intervals of $4M$ attachments gives
    \[
    \Pr(X_M > 4Mj) \leq \frac{1}{2^j} = 2^{-j}
    \]
    for every integer $j \geq 0$.
\end{proof}

Lemma~\ref{lem:uniformtail} gives exponential tails at scale $M$, so the
centered block lengths satisfy the moment bounds needed for Bernstein's
inequality~\cite{BoucheronLugosiMassart2013}. Applying that inequality to
independent blocks yields the following lemma.

\begin{lemma}[Concentration of independent blocks]\label{lem:concentration}
    For independent blocks with means $M_1, \ldots, M_r$, there exists an absolute constant $a>0$ such that, for every $t>0$,
    \[
    \Pr\left(
    \left |\sum_{j=1}^r(X_{M_j}- M_j)\right|>t
    \right)
    \leq
    2\exp\left[
    -a\min\left\{
    \frac{t^2}{\sum_{j} M_j^2}
    ,
    \frac{t}{\max_j M_j}
    \right\}
    \right].
    \]
\end{lemma}
\begin{proof}
    By the uniform block tail lemma, we have $\Pr(X_M > 4Mj) \leq 2^{-j}$ for every integer $j \geq 0$. For any real $u \geq 0$, choosing $j = \lfloor\frac{u}{4M}\rfloor$ gives
    \[
    \Pr(X_M > u) \leq 2^{-j} \leq 2\exp \left(-\frac{u\log 2}{4M}\right).
    \]
    Integrating the tail bound, we obtain the following bound on the $p$-th moment of $X_M$.
    \[
    \E [X_M^p] \leq 2p! \left(\frac{4M}{\log 2}\right)^p, \qquad p\geq 1. 
    \]
    Let $Y_M=X_M-M$ be the centered random variable, so that $\E [Y_M]=0$. Using the inequality $|x-y|^p\leq 2^{p-1}(|x|^p+|y|^p)$ and the previous moment bound, we obtain
    \[
    \E [|Y_M|^p]\leq p!(CM)^p,
    \qquad p\geq2,
    \]
    for some absolute constant $C>0$.

    For independent blocks with means $M_1,\ldots,M_r$, set
    \[
    v=2C^2\sum_{j=1}^{r}M_j^2,
    \qquad
    c=C\max_j M_j.
    \]
    Then, for every $p\geq2$,
    \[
    \mathbb{E}[|Y_{M_j}|^p]
    \leq \frac{p!}{2}(2C^2M_j^2)c^{p-2}.
    \]
    Thus, the centered block lengths satisfy the moment conditions of Bernstein's inequality
    \cite{BoucheronLugosiMassart2013}. Substituting these values of $v$ and $c$ into Bernstein's inequality and absorbing the constant factors, we obtain
    \[
    \Pr\left(
    \left |\sum_{j=1}^r(X_{M_j}- M_j)\right|>t
    \right)
    \leq
    2\exp\left[
    -a\min\left\{
    \frac{t^2}{\sum_{j} M_j^2}
    ,
    \frac{t}{\max_j M_j}
    \right\}
    \right]
    \]
    for some absolute constant $a>0$.
\end{proof}

\subsubsection{Proof of Theorem~\ref{thm:concentration} (Eqs. \eqref{eq:upperone} and \eqref{eq:uppertwo})}
Recall that our concentration requirement is $\Pr (|L-N| > \varepsilon N) \leq \delta$. The idea is to concatenate enough independent blocks to achieve the desired concentration. Choose
\[
r = \lceil A\varepsilon^{-2}\log (2/\delta)\rceil,
\]
where $A > 0$ is a sufficiently large absolute constant. Since the terminal length $L$ includes the seed, our blocks must contribute an expected total of $N-1$ tile attachments to achieve $\E [L] = N$. If $r > N-1$, we use a deterministic assembly of exactly $N$ tiles. Otherwise, we partition $N-1$ into $r$ positive integers $M_1, \ldots, M_r$ differing by at most one.

We concatenate the $r$ appendable blocks by replacing every occurrence of the input interface of each subsequent block with the terminal interface of the preceding block. The seed exposes the input interface of the first block. All other nonnull glues are disjoint across any two blocks. No additional connector tiles are required. 

Since tiles are sampled independently with replacement, the block lengths are independent. Thus,
\[
L = 1 + \sum_{j=1}^r X_{M_j}, \qquad \E[L] = 1 + \sum_{j=1}^r M_j = N.
\]

We choose the block means $M_1, \ldots, M_r$ to differ by at most one so that no single block contributes a disproportionately large amount to the total length. This also allows us to bound the following quantities.
\[
\max_j M_j \leq \frac{2N}{r}, \qquad \sum_{j=1}^r M_j^2 \leq \frac{2N^2}{r}.
\]

Applying the concentration Lemma~\ref{lem:concentration} with $t=\varepsilon N$ and the above inequalities gives
\[
\begin{aligned}
    \Pr(|L-N|>\varepsilon N)
    &\leq 2\exp\left[-a\min\left\{\frac{\varepsilon^2N^2}{\sum_jM_j^2},
                \frac{\varepsilon N}{\max_jM_j}\right\}\right]\\
    &\leq 2\exp\left[-\frac{a}{2}\varepsilon^2r\right]\\
    &\leq \delta.
\end{aligned}
\]
The last inequality follows by choosing a sufficiently large $A$ in our choice for $r$.

From the one-pad construction in Lemma~\ref{lem:oneblock}, block $j$ uses at most $3\log_3(M_j+1)$ tile entries, counting multiplicities. Including the seed, and using the concavity of the logarithm, we obtain
\[
\begin{aligned}
K_1(N,\varepsilon,\delta) &\leq 1+3\sum_{j=1}^{r}\log_3(M_j+1) \leq 1+3r\log_3\left(1+\frac{N-1}{r}\right)\\
&=O\left(r\log(1+N/r)\right).
\end{aligned}
\]

For two-pad systems, Lemma~\ref{lem:twoblock} gives $O(\Phi(M_j))$ tile types for block $j$. Summing over $r$ balanced blocks, we get
\[
K_2(N,\varepsilon,\delta)=O\left(r\Phi(N/r)\right).
\]

Recall that
\[
R = \min\{N, \lceil\varepsilon^{-2}\log(2/\delta)\rceil\}.
\]
In the probabilistic case where $r\leq N-1$, the definitions of $r$ and $R$ give $r=O(R)$. Note that, for either $f(x) = \log(1+x)$ or $f(x) = \Phi(x)$, $f$ is increasing and $f(x)/x$ is decreasing. Consequently, $uf(N/u)$ is increasing in $u$, and replacing $u$ by a constant multiple changes its value by a constant factor. Thus, we can replace $r$ with $R$ in both complexity bounds, obtaining
\[
K_1(N,\varepsilon,\delta)=O\left(R\log(1+N/R)\right)
\quad\text{and}\quad
K_2(N,\varepsilon,\delta)=O\left(R\Phi(N/R)\right).
\]

In the deterministic case, $r>N-1$ implies that $R = \Omega(N)$, since $r=\lceil A\varepsilon^{-2}\log(2/\delta)\rceil$ and $A$ is an absolute constant. From the definition of $R$, we also have $R\leq N$. Therefore, $R=\Theta(N)$. Consequently, both upper bounds are $\Theta(N)$. Since a deterministic assembly of exactly $N$ tiles uses $O(N)$ tile types and has zero failure probability, it satisfies both upper bounds.

Finally, the two-pad construction can be implemented using flexible glues without increasing the number of tile types. Hence $K_{\mathrm{f}}(N, \varepsilon, \delta) \leq K_2(N, \varepsilon, \delta)$, completing the proof.
\subsection{Lower Bounds}
To establish the lower bounds, we only require the assembly to satisfy $\Pr (|L-N|> \varepsilon N) \leq \delta$. We do not require $\E [L] = N$. We first represent the assembly process as a Markov chain and use its stopping-time distribution to derive lower bounds on tile complexity in terms of confidence. We then establish a separate lower bound in terms of accuracy.

\subsubsection{Stopping Transform and Coefficient Bounds}
We represent the assembly process as a Markov chain, where each reachable unfinished interface corresponds to a transient state and each tile attachment corresponds to a transition. All terminal interfaces are represented by a single absorbing state. Let $T = L-1$ denote the random number of tile attachments before absorption.

\begin{definition}[Stopping-time transform]
    For $x\geq 0$, define the stopping-time transform of $T$ as
    \[
        \Psi_T(x) = \E[(1+x)^{-T}] = \sum_{t=0}^{\infty} \Pr(T=t) \cdot \frac{1}{(1+x)^t}.
    \]
\end{definition}

To understand this transform, imagine that before each tile attachment an independent alarm rings with probability $x/(1+x)$. The probability that the alarm does not ring before $t$ attachments is $(1+x)^{-t}$. Thus $\Psi_T(x)$ denotes the probability that the assembly terminates before the alarm rings.

Under this interpretation, there are two possible outcomes: either the assembly terminates or the alarm rings before termination. To represent both outcomes, we extend the Markov chain by introducing a second absorbing state representing the alarm. Then the stopping-time transform gives the probability of reaching the original absorbing state before reaching the alarm state.

Let $n$ be the number of transient states in the Markov chain. For each transient state $1\leq i \leq n$, define
\begin{itemize}
    \item $d_i$: the total number of compatible tile entries at state $i$,
    \item $a_{ij}$: the number of tile entries that lead from transient state $i$ to transient state $j$,
    \item $b_i$: the number of tile entries that lead from transient state $i$ to the original absorbing state, thereby terminating the assembly.
\end{itemize}

Since every compatible tile either leads to an unfinished interface or terminates the assembly, we have
\[
d_i = \sum_{j=1}^n a_{ij} + b_i.
\]

And the probability of transitioning from state $i$ to state $j$ in the Markov chain, given that the alarm has not rung before the attachment, is
\[
P_{ij} = \frac{a_{ij}}{d_i},
\]
while the probability of transitioning directly to the absorbing state is $b_i/d_i$.

We represent these transition counts using the matrices
\[
D =
\begin{pmatrix}
    d_1 & 0 & \cdots & 0\\
    0 & d_2 & \cdots & 0\\
    \vdots & \vdots & \vdots & \vdots\\
    0 & 0 & \cdots & d_n
\end{pmatrix},
\qquad
A = 
\begin{pmatrix}
    a_{11} & a_{12} & \cdots & a_{1n}\\
    a_{21} & a_{22} & \cdots & a_{2n}\\
    \vdots & \vdots & \vdots & \vdots\\
    a_{n1} & a_{n2} & \cdots & a_{nn}
\end{pmatrix},
\qquad
\mathbf{b} =
\begin{pmatrix}
    b_1\\
    b_2\\
    \vdots\\
    b_n
\end{pmatrix}.
\]

Thus, the transition probability matrix among the transient states is given by $P=D^{-1}A$.

Let $f_i(x)$ denote the probability that the assembly terminates before the alarm rings, starting from transient state $i$. Recall that the probability that the alarm does not ring before a tile attachment is $1/(1+x)$. Conditioning on the next attachment, we obtain
\[
f_i(x) = \frac{1}{1+x}\left(
\underbrace{\sum_{j=1}^n \frac{a_{ij}}{d_i}f_j(x)}_{\text{Continue from an unfinished interface}}
+
\underbrace{\frac{b_i}{d_i}}_{\text{Terminate}}
\right).
\]
Multiplying both sides by $(1+x)d_i$ and rearranging gives
\[
(1+x)d_i f_i(x)- \sum_{j=1}^n a_{ij} f_j(x) = b_i.
\]

We have one such equation for each transient state $i=1,\ldots,n$. Collecting the functions $f_i(x)$ into a column vector
\[
\mathbf{f}(x) =
\begin{pmatrix}
    f_1(x)\\
    f_2(x)\\
    \vdots\\
    f_n(x)
\end{pmatrix},
\]
we can express the system of equations in matrix form as
\[
((1+x)D-A)\mathbf{f}(x) = \mathbf{b}.
\]

Let $s\in\{1,\ldots,n\}$ be the starting state of the assembly. By the definition of the stopping-time transform, we have $\Psi_T(x) = f_{s}(x)$. Since the assembly is haltable, the probability of remaining in a transient state approaches zero as the number of attachments increases. Therefore, $P^k \to 0$ as $k\to \infty$, implying that the spectral radius of $P$ satisfies $\rho(P) < 1$. Hence, $(1+x)I - P$ is invertible for all $x\geq 0$. Since $D$ is also invertible and $P=D^{-1}A$, it follows that
\[
(1+x)D - A = D((1+x)I - P)
\]
is invertible. Applying Cramer's rule to the system of equations $((1+x)D-A)\mathbf{f}(x) = \mathbf{b}$ gives
\[
\Psi_T(x) = f_{s}(x) = \frac{H(x)}{B(x)}, \qquad
B(x) = \det((1+x)D-A),
\]
where $H(x)$ is the determinant obtained by replacing column $s$ of $(1+x)D-A$ with $\mathbf{b}$. Since entries of both matrices used in Cramer's rule are polynomials in $x$ with integer coefficients, their determinants $H(x)$ and $B(x)$ are also polynomials with integer coefficients.

To use this polynomial representation in our lower-bound argument, we first establish that both polynomials have nonnegative coefficients and then bound the degree and sum of the coefficients of $B(x)$.

\begin{lemma}[Nonnegative integer representation]
    The polynomials $H(x)$ and $B(x)$ have nonnegative integer coefficients and satisfy
    \[
    B(0) = H(0) \geq 1, \qquad \deg B \leq n, \qquad B(1)\leq \prod_i (2d_i -a_{ii}) \leq \prod_i 2d_i.
    \]
\end{lemma}
\begin{proof}
    Represent the extended Markov chain as a weighted directed graph with two absorbing states $0$ and $\dagger$, representing assembly termination and the alarm, respectively. From each transient state $i$, introduce the following directed edges:
    \begin{itemize}
        \item an edge to $j\neq i$ of weight $a_{ij}$,
        \item an edge to $0$ of weight $b_i$,
        \item an edge to $\dagger$ of weight $xd_i$.
    \end{itemize}
    The sum of the outgoing edge weights from transient state $i$, excluding self-loops, is
    \[
        \sum_{j\neq i} a_{ij} + b_i + xd_i = (1+x)d_i - a_{ii},
    \]
    which is exactly the $i$-th diagonal entry of $(1+x)D - A$. Thus, self-loops are omitted since their contribution cancels in the diagonal entries of the matrix.

    Let $e_i$ denote the $i$-th standard basis row vector. We represent each edge from transient state $i$ to transient state $j$ using $e_i - e_j$, and each edge from $i$ to either absorbing state using $e_i$. Multiplying these vectors by their corresponding edge weights and summing over all outgoing edges of state $i$, we obtain the $i$-th row of $(1+x)D-A$ as
    \[
        \sum_{j \neq i} a_{ij}(e_i - e_j) + b_i e_i + xd_i e_i.
    \]

    Using the above representation of each row $1\leq i \leq n$ in $(1+x)D-A$, we can express $B(x)$ as the determinant of a matrix whose rows are sums of weighted vectors. By multilinearity of the determinant, we expand $B(x)$ by selecting one term from each row. Since each term in a row represents an outgoing edge from a transient state, each term in the determinant expansion corresponds to selecting exactly one outgoing edge from each transient state.

    If the selected edges contain a directed cycle, the assembly returns to a previously exposed interface after a sequence of tile attachments. Following only these selected transitions would cause the assembly to repeat the cycle indefinitely without reaching an absorbing state. The corresponding row vectors sum to zero and are therefore linearly dependent. Hence, the determinant is zero, and selections containing directed cycles do not contribute to $B(x)$.

    If the selected edges contain no directed cycles, following these transitions, the assembly never returns to a previously exposed interface. Since each transient state has exactly one selected outgoing edge, every selected path eventually reaches one of the two absorbing states. Thus, the selected edges form a directed forest rooted at $0$ and $\dagger$. Simultaneously arranging the rows and columns in topological order gives an upper triangular matrix with all diagonal entries equal to one. Therefore, its determinant is one.

    Therefore, only acyclic selections contribute to $B(x)$, with each contributing the product of its edge weights. Since all edge weights are polynomials in $x$ with nonnegative integer coefficients, $B(x)$ has nonnegative integer coefficients.

    To establish the nonnegativity of $H(x)$, we redirect every incoming edge to the absorbing state $0$ to the starting state $s$. For every transient state $i$ with an edge to absorbing state $0$, the corresponding row contribution changes from $b_ie_i$ to $b_i(e_i - e_s)$. Thus, redirecting these edges subtracts the column vector $\mathbf{b}$ from column $s$ of $(1+x)D-A$. By linearity of determinants, the resulting determinant is $B(x)-H(x)$.

    If the selected path from $s$ originally reaches $0$, redirecting the last edge in the path back to $s$ creates a directed cycle. Such selections no longer contribute to the determinant. However, if the selected path from $s$ reaches $\dagger$, redirecting the edges does not create any cycles. Thus, $B(x)-H(x)$ is the sum of weights of forests in which $s$ leads to $\dagger$. Since $B(x)$ is the sum of weights of all forests, $H(x)$ is therefore the sum of weights of forests in which $s$ leads to $0$. Hence, $H(x)$ also has nonnegative integer coefficients.

    At $x=0$, all edges leading to the alarm state have weight zero. Thus, every forest with nonzero contribution leads to the assembly termination state, giving $B(0) = H(0)$. Since the assembly is haltable, every transient state has a path to the termination state. Selecting edges along the shortest such paths gives at least one directed forest with positive integer weight. Therefore, $B(0)=H(0)\geq 1$.

    At $x=1$, the sum of outgoing edge weights from transient state $i$ is
    \[
        \sum_{j\neq i}a_{ij} + b_i + d_i = 2d_i - a_{ii}.
    \]
    If we allow all selections of one outgoing edge from each transient state, including selections containing cycles, their total weight is
    \[
        \prod_i (2d_i - a_{ii}).
    \]
    Since $B(1)$ accounts only for acyclic selections and all edge weights are nonnegative, we have
    \[
        B(1) \leq \prod_i (2d_i - a_{ii}) \leq \prod_i 2d_i.
    \]
    Finally, since each forest contains exactly $n$ selected edges, and each edge weight contributes at most one power of $x$, we have $\deg B \leq n$.
\end{proof}

The following corollary relates the degree and the sum of coefficients of $B(x)$ to the tile complexity $m$.

\begin{corollary}[Coefficient Bounds]\label{cor:coefficient}
    For a tile system with $m$ tile entries, we have $\deg B \leq m$ and
    \[
        B(1) \leq 2^m \qquad \text{for one-pad systems},
    \]
    \[
        B(1) \leq (2m)^m \qquad \text{for all three models}.
    \]
\end{corollary}
\begin{proof}
    Since each tile has exactly one east interface, $n\leq m$. Thus, by the previous lemma, $\deg B \leq n \leq m$.

    For one-pad systems, each tile entry is compatible with at most one distinct exposed interface, giving $\sum_i d_i \leq m$. Since $2d_i \leq 2^{d_i}$, we have
    \[
        B(1) \leq \prod_i 2d_i \leq 2^{\sum_i d_i} \leq 2^m.
    \]

    In two-pad and flexible-glue systems, the same tile entry may be compatible with multiple interfaces. However, $d_i \leq m$ for every $i$. Therefore,
    \[
        B(1) \leq \prod_i 2d_i \leq (2m)^n \leq (2m)^m.
    \]
\end{proof}

\subsubsection{Confidence Lower Bounds}
We now use the concentration requirement to obtain lower bounds on $\deg B$ and $B(1)$. Combining these with Corollary~\ref{cor:coefficient} gives lower bounds on tile complexity.

\begin{lemma}[Confidence Lower Bounds]\label{lem:confidence-lower}
    Let $m$ be the number of tile entries in a haltable system satisfying
    \[
        \Pr(|L-N| > \varepsilon N) \leq \delta.
    \]
    Then, for one-pad systems,
    \[
        m = \Omega(G),
    \]
    and for two-pad systems and systems with flexible glues,
    \[
        m = \Omega\left(\max\left\{S, \frac{G}{\log(2+G)}\right\}\right).
    \]
\end{lemma}
\begin{proof}
    Recall that $\Psi_T(x) = H(x)/B(x)$. Taking logarithms, we have
    \[
        \log \Psi_T(x) = \log H(x) - \log B(x).
    \]
    Differentiating with respect to $x$ and rearranging gives
    \[
        \frac{B'(x)}{B(x)} = \frac{H'(x)}{H(x)} - \frac{\Psi_T'(x)}{\Psi_T(x)}.
    \]

    Since $H(x)$ has nonnegative coefficients and $H(0)\geq 1$, we have $H'(x)\geq 0$ and $H(x)>0$ for $x\geq 0$. Therefore,
    \[
        \frac{B'(x)}{B(x)} \geq -\frac{\Psi_T'(x)}{\Psi_T(x)}.
    \]

    Let $\mathcal{W}$ denote the event that the assembly terminates before the alarm rings. Differentiating the stopping-time transform gives
    \[
        \Psi_T'(x) = -\frac{1}{1+x}\E[T(1+x)^{-T}].
    \]

    Since $\Pr(\mathcal{W}\mid T=t) = (1+x)^{-t}$ and $\Pr(\mathcal{W}) = \Psi_T(x)$, we have
    \[
        \E[T\mid \mathcal{W}] = \sum_t t\Pr(T=t\mid \mathcal{W}) = \frac{1}{\Psi_T(x)} \E[T(1+x)^{-T}].
    \]

    Therefore,
    \[
    \frac{B'(x)}{B(x)} \geq -\frac{\Psi_T'(x)}{\Psi_T(x)} = \frac{1}{1+x} \E[T \mid \mathcal{W}].
    \]

    Write $B(x) = \sum_j \beta_j x^j$, where $\beta_j \geq 0$. Then
    \[
        \frac{xB'(x)}{B(x)} = \frac{\sum_j j\beta_j x^j}{\sum_j \beta_j x^j}.
    \]
    This gives a weighted average of the degrees of the terms of $B(x)$, which cannot exceed the degree of $B(x)$. Hence,
    \[
        m \geq \deg B \geq \frac{xB'(x)}{B(x)} \geq \frac{x}{1+x} \E[T\mid\mathcal{W}].
    \]

    To obtain a stronger lower bound on $\deg B$, we want to choose a large enough alarm parameter $x$ while ensuring that assemblies terminating within the desired length interval have probability at least $\delta$ of completing before the alarm rings.
    
    Let $\mathcal{E}=\{|L-N|\leq \varepsilon N\}$ denote the event that the assembly terminates within the desired length interval. By the concentration requirement, $\Pr(\mathcal{E})\geq 1-\delta$. Since $\varepsilon \leq 1/2$, on $\mathcal{E}$ we have $N/2 \leq L \leq 3N/2$. Since $T = L-1$, we use the bounds $N/4 \leq T \leq 2N$ for $N\geq 4$.

    Using $T\leq 2N$ and $\log(1+x) \leq x$, we have
    \[
        (1+x)^{-T} \geq (1+x)^{-2N} \geq e^{-2Nx}.
    \]
    To ensure $e^{-2Nx}\geq \delta$, we require
    \[
        x \leq \frac{\log(1/\delta)}{2N}.
    \]
    To simplify the subsequent bounds involving $x/(1+x)$ and $B(1)$, we additionally restrict $x\leq 1/2$. Thus, we choose
    \[
        x = \min\left\{\frac{1}{2},\frac{\log(1/\delta)}{2N}\right\} = \frac{S}{2N},
    \]
    where $S=\min\{N,\log(1/\delta)\}$ as defined in Equation~\ref{eq:parameters}. With this choice, on $\mathcal{E}$ we have
    \[
        (1+x)^{-T} \geq e^{-2Nx} = e^{-S} \geq \delta. 
    \]

    From our choice of $x$, we have $\Pr(\mathcal{W}\mid\mathcal{E}) \geq \delta$. Since $\Pr(\mathcal{E})\geq 1-\delta$,
    \[
        \Pr(\mathcal{E}\,\cap\,\mathcal{W}) \geq (1-\delta)\cdot\delta \geq \frac{\delta}{2},
    \]
    where the last inequality follows from $\delta \leq 1/2$. On the other hand,
    \[
        \Pr(\mathcal{E}^c\,\cap\,\mathcal{W}) \leq \Pr(\mathcal{E}^c) \leq \delta.
    \]
    Therefore,
    \[
        \Pr(\mathcal{E}\mid\mathcal{W}) \geq \frac{1}{3}.
    \]
    
    Thus, among the assemblies that terminate before the alarm rings, at least one-third terminate within the desired length interval. Since $T\geq N/4$ on $\mathcal{E}$ and $T\geq 0$ otherwise, we obtain the expected number of tile attachments given that the assembly terminates before the alarm rings as
    \[
        \E[T\mid \mathcal{W}] \geq \frac{N}{4}\cdot\Pr(\mathcal{E}\mid\mathcal{W}) \geq \frac{N}{12}.
    \]

    Since $x = S/(2N)$ and $x\leq 1/2$, we have
    \[
        \frac{xB'(x)}{B(x)} \geq \frac{2x}{3}\cdot\frac{N}{12} = \frac{S}{36}.
    \]
    Consequently, $m \geq \deg B \geq S/36$, giving $m=\Omega(S)$ for all three models.

    We now obtain a lower bound on $B(1)$. Let $J$ be a random variable with $\Pr(J=j) = \frac{\beta_jx^j}{B(x)}$.
    Then
    \[
        \E[J] = \frac{xB'(x)}{B(x)} \geq \frac{S}{36}.
    \]
    Moreover,
    \[
        \E[x^{-J}] = \sum_j x^{-j} \frac{\beta_j x^j}{B(x)} = \frac{B(1)}{B(x)}.
    \]
    Since $0 < x \leq 1/2$, the function $x^{-z}$ is convex and increasing in $z$. Applying Jensen's inequality, we have
    \[
        \E[x^{-J}] \geq x^{-\E[J]} \geq x^{-S/36}.
    \]
    Since $B(x) \geq B(0) \geq 1$, we obtain
    \[
        B(1) = B(x)\E[x^{-J}] \geq x^{-S/36}.
    \]
    Taking logarithms and substituting $x=S/(2N)$, we have
    \[
        \log B(1) \geq \frac{S}{36}\log\left(\frac{2N}{S}\right) \geq \frac{S}{36}\log\left(1+\frac{N}{S}\right),
    \]
    where the last inequality follows from $S\leq N$.

    Recall that $G = S\log(1+N/S)$ as defined in Equation~\ref{eq:parameters}. Therefore, for every system we have
    \[
        \log B(1) \geq \frac{G}{36}.
    \]

    From Corollary~\ref{cor:coefficient}, we obtain
    \[
        m\log 2 \geq \log B(1) \geq \frac{G}{36} \qquad \text{and} \qquad m\log(2m) \geq \log B(1) \geq \frac{G}{36}
    \]
    for one-pad systems and for all systems, respectively.

    For one-pad systems, $m\log 2 \geq G/36$ gives $m=\Omega(G)$. Since $S\leq N$, we have $G\geq S\log 2$ and therefore, $G=\Omega(S)$. Thus, combining the bounds for $\deg B$ and $B(1)$ we have $m=\Omega(G)$ for one-pad systems.

    For two-pad systems and flexible glues, if $m\geq G$, then $m=\Omega(G/\log(2+G))$ follows immediately. Otherwise, $m<G$, so $\log(2m) \leq \log(2G) = O(\log(2+G))$. Since $m\log(2m)\geq G/36$, we obtain
    \[
        m = \Omega\left(\frac{G}{\log(2+G)}\right).
    \]
    Combining this with the earlier degree lower bound for all systems $m=\Omega(S)$ gives
    \[
        m = \Omega\left(\max\left\{S, \frac{G}{\log(2+G)}\right\}\right).
    \]

    For $N\leq 3$, we have $S,G\leq 3$. Since $m\geq 1$, the stated lower bounds also hold.
\end{proof}

\subsubsection{Accuracy Lower Bound}
To obtain a lower bound in terms of accuracy, we first bound the probability of an assembly terminating after exactly $k$ tile attachments. We then use this bound to determine the number of interfaces needed to achieve the desired accuracy.

\begin{lemma}\label{lem:stopping-prob}
    For any finite, time-homogeneous absorbing Markov chain with $n$ transient states and absorption time $T$,
    \[
        k\Pr(T=k) \leq n,
    \]
    for every integer $k\geq 1$.
\end{lemma}
\begin{proof}
    Consider an assembly that terminates after exactly $k$ tile attachments, and observe it after $0\leq t< k$ attachments. The assembly needs exactly $k-t$ additional attachments. Let $U_t$ denote the exposed interface after $t$ attachments. By the Markov property, given $U_t = u$, the probability of these remaining attachments depends only on the exposed interface $u$, regardless of the number of attachments already made. Let $\Pr_u$ denote the probability when starting from interface $u$. Therefore,
    \[
        \Pr(T=k) = \sum_{u=1}^n \Pr(T>t, U_t = u) \Pr_u(T=k-t).
    \]
    Since $\Pr(T>t, U_t=u)\leq 1$, we have
    \[
        \Pr(T=k) \leq \sum_{u=1}^n \Pr_u(T=k-t).
    \]
    Summing over all observation times $t=0,\ldots,k-1$ and rearranging the summations, we obtain
    \[
        k\Pr(T=k) \leq \sum_{u=1}^n \sum_{t=0}^{k-1} \Pr_u(T=k-t) \leq n.
    \]

    The last inequality follows because, for each interface $u$, the values $k-t$ correspond to distinct possible values of the absorption time, whose probabilities sum to at most one.
\end{proof}

\begin{lemma}[Accuracy Lower Bound]\label{lem:accuracy-lower}
    Any tile system with $m$ tile entries satisfying
    \[
        \Pr(|L-N|>\varepsilon N)\leq \delta
    \]
    requires
    \[
        m=\Omega\left(\min\{N,\varepsilon^{-1}\}\right).
    \]
\end{lemma}
\begin{proof}
    By the concentration requirement,
    \[
        \Pr((1-\varepsilon)N\leq L \leq (1+\varepsilon)N) \geq 1-\delta.
    \]
    
    Since $T=L-1$ is an integer, let
    \[
        a = \lceil(1-\varepsilon)N\rceil -1, \qquad
        b = \lfloor(1+\varepsilon)N\rfloor -1.
    \]
    
    We have $\Pr(a \leq T \leq b)\geq 1-\delta$. Let $w=b-a+1$ denote the number of integers in the interval $[a,b]$.

    Substituting the definitions of $a$ and $b$ we have
    \[
        w = \lfloor(1+\varepsilon)N\rfloor - 1 - \lceil(1-\varepsilon)N\rceil + 1 + 1 \leq 2\varepsilon N + 1.
    \]

    For $N\geq 4$, since $\varepsilon \leq 1/2$ we have
    \[
        a \geq (1-\varepsilon)N-1 \geq \frac{N}{2}-1 \geq \frac{N}{4} \geq 1.
    \]

    By Lemma~\ref{lem:stopping-prob},
    \[
        \Pr(a\leq T\leq b) = \sum_{k=a}^b \Pr(T=k) \leq \sum_{k=a}^b\frac{n}{k} \leq \frac{nw}{a}.
    \]

    Combining this with the concentration requirement and using $\delta\leq 1/2$, we obtain
    \[
        n \geq \frac{a(1-\delta)}{w} \geq \frac{a}{2w}.
    \]

    Using $m\geq n$, $a\geq N/4$ and substituting $w$, we obtain
    \[
        m \geq n \geq \frac{N}{8(2\varepsilon N + 1)} \geq \frac{1}{24}\cdot\frac{N}{\max \{1, \varepsilon N\}}.
    \]
    
    Therefore,
    \[
        m\geq \frac{1}{24}\cdot\frac{N}{\max \{1, \varepsilon N\}} = \frac{\min\{N,\varepsilon^{-1}\}}{24} = \Omega(\min\{N,\varepsilon^{-1}\}).
    \]

    For $N\leq 3$, since $m\geq 1$ and $\min\{N,\varepsilon^{-1}\}\leq 3$, the lower bound holds as well.
\end{proof}

\medskip
\noindent
\textbf{Proof of Theorem~\ref{thm:concentration} (Eqs. \eqref{eq:lowerone} and \eqref{eq:lowertwo})}
Combining the confidence and accuracy lower bounds from Lemmas~\ref{lem:confidence-lower} and \ref{lem:accuracy-lower} completes the proof.

\subsection{Tight Fixed-Accuracy Regimes}
Theorem~\ref{thm:concentration} gives tight bounds in two important
regimes. For fixed $\varepsilon$ and $\delta$, the asymptotic
complexities match those for prescribed expectation alone.
For fixed $\varepsilon$ and $\delta=N^{-c}$, where $c>0$ is fixed,
the optimal complexities are $\Theta(\log^2 N)$ for one-pad
systems and $\Theta(\log^2 N/\log\log N)$ for two-pad systems
and flexible glues. These bounds follow by substituting the
respective parameter values into Theorem~\ref{thm:concentration}. 

\begin{corollary}[Tight regimes]\label{cor:tight}
For fixed $\varepsilon$, fixed $\delta$, and fixed $c>0$,
\begin{align*}
K_1(N,\varepsilon,N^{-c})&=\Theta_{\varepsilon,c}(\log^2N),\\
K_a(N,\varepsilon,N^{-c})&=\Theta_{\varepsilon,c}(\log^2N/\log\log N) \quad (a=2,f),\\
K_1(N,\varepsilon,\delta)&=\Theta_{\varepsilon,\delta}(\log N),\\
K_a(N,\varepsilon,\delta)&=\Theta_{\varepsilon,\delta}(\log N/\log\log N) \quad (a=2,f).
\end{align*}
\end{corollary}

\section{Conclusions and Open Problems}\label{sec:conclusions}

We studied the tile complexity of programming the length of probabilistic
linear assemblies when tile multiplicities contribute to the cost. For
one-pad systems, we obtained the sharp bound $3\log_3 N+O(1)$ and an exact
characterization that permits efficient computation of the minimum.
For two-pad systems and flexible glues, we obtained matching
$\Theta(\log N/\log\log N)$ bounds for every sufficiently large integer
target $N$. We also determined the optimal cost of concentration at fixed
relative accuracy: constant failure probability preserves the complexity
of specifying the mean alone, while failure probability $N^{-c}$, for
fixed $c>0$, requires $\Theta(\log^2 N)$ entries in the one-pad model and
$\Theta(\log^2 N/\log\log N)$ in the two-pad and flexible-glue models.
All constructions attain expected length exactly $N$. These results
quantify how local binding rules and the required reliability jointly
determine the cost of controlling assembly length.

Several questions remain.

\paragraph{The full accuracy--confidence tradeoff.}
The bounds of Theorem~\ref{thm:concentration} do not match throughout
the full range of $N$, $\varepsilon$, and $\delta$. A central question
is the optimal dependence on $\varepsilon$ when the relative error
decreases with $N$. For example, for fixed $\delta$ and
$\varepsilon=N^{-\alpha}$ with fixed $0<\alpha<1/2$, our one-pad lower
and upper bounds are $\Omega(N^\alpha)$ and
$O(N^{2\alpha}\log N)$, respectively. Closing this gap would clarify
whether concatenating independent blocks is optimal, or whether other
constructions can achieve comparable concentration with fewer tile entries.

\paragraph{Exact optimization for richer interfaces.}
The exact characterization of $C_1(N)$ suggests studying the value
problems $\operatorname{MIN}_2$ and $\operatorname{MIN}_{\mathrm f}$.
Can $C_2(N)$ and $C_{\mathrm f}(N)$ be computed in time polynomial in
the binary input length $\log N$, or is either problem computationally
hard? A structural description of optimal systems could also determine
sharp leading constants in their asymptotic bounds. Although two-pad
systems and flexible glues have the same asymptotic complexity, the
possible savings from flexible compatibility at the level of exact
minima remain to be understood.

\paragraph{Assemblies of bounded width.}
A natural extension is to terminal rectangles of fixed height $k$ and
random length $L$. Under multiplicity-based sampling, what tile complexity
is required to achieve $\mathbb{E}[L]=N$, with or without a prescribed
concentration guarantee? Determining the dependence on $k$, beginning
with height two, would clarify how additional geometric space changes
the resources needed to control length. In particular, which lower-bound
arguments extend when growth can expose several attachment sites and
use cooperative binding?  The authors are investigating this extension and welcome inquiries about ongoing work.

\paragraph{Robustness to concentration errors.}
The constructions assume prescribed relative tile concentrations.
For $0<\eta<1$, suppose the actual concentration of each tile type $t$
may lie anywhere in
$[(1-\eta)\mu(t),(1+\eta)\mu(t)]$. Determine the cost of maintaining
$\Pr(|L-N|>\varepsilon N)\le\delta$ uniformly over these perturbations,
with exact mean $N$ required at the nominal concentrations. Can the
asymptotic bounds established here be retained for any fixed positive
$\eta$, and how does the optimal cost depend on the permitted
concentration error?

\section*{Generative AI Disclosure}

The authors used Astra (OpenAI) as a research assistant in the
development of the mathematical results presented in this paper,
as well as in refining the exposition and presentation of the
manuscript. The authors have carefully reviewed and verified all
results, proofs, and mathematical arguments, and take full
responsibility for the correctness and integrity of the work.

\bibliographystyle{plain}
\bibliography{citations}

\end{document}